\documentclass[10pt,journal,compsoc]{IEEEtran}

\ifCLASSOPTIONcompsoc
  \usepackage[nocompress]{cite}
\else
  \usepackage{cite}
\fi

\usepackage{amsmath,amssymb,amsfonts}
\usepackage{algorithm}
\usepackage{algorithmic}
\usepackage{enumitem}
\usepackage{graphicx}
\usepackage{booktabs}
\usepackage{multirow}
\usepackage{xcolor}
\usepackage{tikz}
\usetikzlibrary{arrows.meta,positioning,shapes.geometric,fit,calc,backgrounds}
\usepackage{url}
\usepackage[hidelinks]{hyperref}

\setlist{itemsep=1pt,topsep=2pt,parsep=0pt}
\AtBeginDocument{%
  \setlength{\abovedisplayskip}{4.2pt plus 1.5pt minus 1.5pt}%
  \setlength{\belowdisplayskip}{4.2pt plus 1.5pt minus 1.5pt}%
  \setlength{\abovedisplayshortskip}{2pt plus 1pt minus 1pt}%
  \setlength{\belowdisplayshortskip}{2pt plus 1pt minus 1pt}%
}

\begin{document}

\title{In-Place Weight-Space Surgery for Learned Cardinality Estimators Under Long-Tail Errors and Data Drift}

\author{Kaixin~Zhang,
        Songyang~Xu,
        Jiejun~Sheng,
        Yingze~Li,
        Yu~Yan,
        Qiushi~Zhang\IEEEauthorrefmark{1},
        and~Hongzhi~Wang\IEEEauthorrefmark{1}%
\IEEEcompsocitemizethanks{%
\IEEEcompsocthanksitem K.~Zhang, S.~Xu, J.~Sheng, and Q.~Zhang are with the School of Computer Science, Northeast Electric Power University, Jilin, China. E-mail: zhangkaixin@neepu.edu.cn; 1319568705@qq.com; 1007694935@qq.com; zhangqiushi@neepu.edu.cn.
\IEEEcompsocthanksitem Y.~Li, Y.~Yan, and H.~Wang are with the Massive Data Computing Lab, Harbin Institute of Technology, China. E-mail: 23b903046@stu.hit.edu.cn; yuyan@hit.edu.cn; wangzh@hit.edu.cn.
\IEEEcompsocthanksitem \IEEEauthorrefmark{1}Corresponding authors: Qiushi Zhang and Hongzhi Wang.}}

\markboth{IEEE TRANSACTIONS ON KNOWLEDGE AND DATA ENGINEERING}%
{Zhang \MakeLowercase{\textit{et al.}}: In-Place Weight-Space Surgery for Learned Cardinality Estimators}

\IEEEtitleabstractindextext{%
\begin{abstract}
Deployed learned cardinality estimators suffer from severe static long-tail Q-errors and distribution shift under data updates. Gradient-based continual learning perturbs shared representations and triggers costly join-order regressions, whereas full retraining is slow and language-model editors break causal masks and multi-table joins. We propose an in-place weight-space surgery framework that repairs query-driven (QD) and star-join autoregressive data-driven (DD) estimators with zero gradient-descent iterations, zero added parameters, and no inference overhead. The framework combines automatic computational-graph introspection with a memory-bounded differentiable star-join contraction (1.44 GiB vs. over 73.1 GiB for naive autograd), solves mask-preserving multi-layer updates in the dual tangent space via re-linearized functional Schur-complement generalized cross-validation, and enforces physical plan safety through a four-gate sandbox with validation ray calibration. Across 7 architectures and 23 static and multi-ratio drift snapshots on STATS and 36.2M-row IMDB, our method wins or ties on 93.5\% of tasks against warm baselines (89.5\% to 98.0\% against continual-learning and model-editing baselines), achieves the fastest DuckDB 2.0.1 SQL execution time, and runs 15.4x to 49.5x faster than QD retraining (17.9x warm and 10.7x cold-start faster than IMDB DD retraining) while supporting zero-API cached replay.
\end{abstract}

}

\maketitle
\IEEEdisplaynontitleabstractindextext
\IEEEpeerreviewmaketitle

\IEEEraisesectionheading{\section{Introduction}\label{sec:intro}}

\IEEEPARstart{C}{ardinality} estimation (CardEst) governs physical plan selection in relational query optimizers, directly determining join ordering, access-path choice, and memory allocation~\cite{selinger1979access,leis2015good}. Over the past decade, learned cardinality estimators have reduced multi-table join estimation error by orders of magnitude compared with independence-assuming histograms, spanning two architectural families: \emph{query-driven (QD)} estimators that map featurized SQL predicates and arbitrary join topologies (including chain and cyclic joins) directly to scalar log-cardinalities, exemplified by set networks (MSCN~\cite{kipf2019mscn}), lightweight range models (LW-NN~\cite{dutt2019selectivity}), tree Transformers (QueryFormer~\cite{zhao2022queryformer}), and cross-attention dynamic-histogram hybrids (ALECE~\cite{li2023alece}); and \emph{data-driven (DD)} autoregressive density estimators that model tuple distributions over large join-key domains without query supervision, exemplified by Naru~\cite{yang2019naru}, NeuroCard~\cite{yang2020neurocard}, and FactorJoin~\cite{wu2023factorjoin}.

Despite strong benchmark medians, deploying learned cardinality estimators in production database management systems (DBMSs) exposes a post-deployment maintenance dilemma across two operational regimes:
\begin{enumerate}[leftmargin=1.35em,label=\arabic*)]
    \item \textbf{Static long-tail estimation failures ($0\%$ data drift):} Even on an unchanged database snapshot, high-selectivity multi-predicate correlations and skewed foreign-key fanouts produce severe tail Q-errors ($P_{95} > 10^3$ on 36.2M-row \texttt{IMDB}), forcing dynamic-programming (DP) optimizers into costly hash-join build/probe reversals~\cite{wang2021ready,han2021cardinality}.
    \item \textbf{Dynamic distribution shift under multi-ratio data updates:} Continuous tuple insertions ($+10\%$ to $+100\%$), correlated deletions ($-10\%$ to $-70\%$), and mixed updates ($20\%$ to $80\%$ data modification ratios) invalidate learned cross-column and cross-table correlations. Full retraining restores accuracy only at substantial compute cost—requiring $878.7\text{s}$ per update for 20-epoch 6-table autoregressive MADE models on \texttt{IMDB}—whereas leaving weights unchanged causes stale join estimates to degrade rapidly.
\end{enumerate}

Existing post-deployment maintenance strategies fall short of jointly achieving tail-error repair, anchor non-regression, architectural generality, and physical plan safety. First, gradient-based continual fine-tuning methods—including experience replay, explicit starting-point $L^2$-SP regularization~\cite{li2018explicit}, Elastic Weight Consolidation (EWC~\cite{kirkpatrick2017ewc}), drift-driven incremental updating (DDUp~\cite{kurmanji2023ddup}), and lifelong modular query-driven adaptation (LIMAO~\cite{zhang2025limao})—rely on iterative stochastic gradient descent (SGD) over small diagnostic buffers. Because dense gradient updates perturb shared internal representations globally, fixing a handful of long-tail failures routinely induces severe regressions ($>10\times$ Q-error inflation) on previously accurate \emph{anchor} queries, triggering net SQL execution slowdowns despite improved mean Q-error. Second, architecture-specific refresh mechanisms, such as updating input histograms in ALECE~\cite{li2023alece} or sketches in LW-NN~\cite{dutt2019selectivity}, leave internal cross-table attention and nonlinear weights frozen, failing when join correlations shift. Third, closed-form factual model-editing techniques from natural language processing (ROME~\cite{meng2022rome}, MEMIT~\cite{meng2023memit}, and AlphaEdit~\cite{fang2025alphaedit}) target isolated rank-1 token associative memories; they suffer hidden-subspace rank collapse on compact continuous selectivity layers, cannot differentiate through multi-table star-join contractions ($D_k = 2{,}529{,}038$ distinct keys in \texttt{IMDB}), violate binary MADE causal masks, and enforce no SQL physical invariants.

Crucially, our empirical audit of physical query execution in \texttt{DuckDB 2.0.1}~\cite{raasveldt2019duckdb} reveals an overlooked optimizer phenomenon: \emph{Selinger DP join-order phase transitions under anchor drift}. Even when a weight update reduces holdout $P_{95}$ Q-error by over $60\%$, allowing unconstrained perturbations on well-estimated validation anchors ($\tau_{\mathrm{qreg}}=100\%$) can push sensitive 1--2 table sub-plans across a join-cost threshold, doubling SQL execution latency on already well-calibrated static workloads (e.g., ALECE on static \texttt{STATS}: $1.36\text{s}$--$1.44\text{s}\rightarrow 2.76\text{s}$ with $24$ plan regressions; Fig.~\ref{fig:e2e_speed}a). Consequently, post-deployment cardinality repair cannot be formulated purely as unconstrained point-error minimization; it must explicitly bound anchor degradation in closed form while respecting SQL physical structure.

To address these challenges, we propose an \textbf{in-place weight-space surgery} framework that repairs deployed PyTorch learned cardinality estimators across static long-tail failures and multi-ratio data drift with \emph{zero SGD iterations, zero added parameters, and $1.00\times$ online inference cost}. Our framework couples a deterministic multi-layer closed-form dual tangent engine and a four-gate SQL physical safety sandbox with an abstract-syntax-tree (AST)-verified LLM diagnostic agent whose synthesized closed-form surgery programs can also be cached per estimator topology and replayed across subsequent drift cycles with zero recurring API calls.

Our key technical contributions are summarized as follows:
\begin{itemize}[leftmargin=1.15em]
    \item \textbf{Computational-Graph Introspection and Memory-Bounded Multi-Table Star-Join Contraction (Section~\ref{sec:layer1}):} We design \texttt{AutoGraphIntrospector} to automatically discover editable 2D/3D linear, transposed, and causally masked weight slots across heterogeneous PyTorch estimators (including zero-shot transfer to an unseen \texttt{GNN-CardEst} graph network). For multi-table autoregressive DD estimators over single-equivalence-class star joins, we construct a unified differentiable join graph over $2.53\times 10^6$-key domains. Combining table-local 2D factorized cotangents, analytical partner-table adjoints, batched vector-Jacobian products, and content-addressed probability/Jacobian caches reduces peak GPU VRAM on 36.2M-row \texttt{IMDB} from $>73.1\text{ GiB}$ (out-of-memory) to $1.44\text{ GiB}$ with exact mathematical equivalence.
    \item \textbf{Multi-Layer Re-Linearized Functional Schur-Complement GCV Solver with Zero Mask Leakage (Section~\ref{sec:layer2}):} Within a Zero-SGD sandbox, we formulate multi-layer weight surgery in the $n\times n$ dual neural tangent space ($n = n_d + n_a \ll P$) over $1$--$3$ damped Gauss-Newton re-linearization steps. By isolating diagnostic directions orthogonal to validation anchors via the functional Schur complement $S = K_{dd} - K_{da}(K_{aa}+\mu_a I)^{-1}K_{ad}$ and selecting optimal spectral damping via Craven--Wahba generalized cross-validation (GCV~\cite{craven1978gcv}) with automatic noise-fit abstention, Hadamard primal projection guarantees identically zero causal-mask leakage ($0.0$).
    \item \textbf{Four-Gate Physical Safety Sandbox and Pareto Anchor-Budget Ray Calibration (Section~\ref{sec:layer3}):} Candidate updates pass structural/mask sanity, physical anchor severity checks, and (for featurized QD models) counterfactual SQL superset monotonicity and 1--2 table sub-plan rank stability, followed by closed-form validation ray calibration $\Theta(\beta^*) = \Theta_0 + \beta^*\Delta\Theta$ under tolerable validation-anchor regression budget $\tau_{\mathrm{qreg}}$. Setting $\tau_{\mathrm{qreg}} = 35\%$ retains $>97\%$ of peak tail $P_{95}$ reduction while cutting severe holdout anchor degradation on \texttt{STATS} by more than half ($3.20\% \to 1.49\%$) and eliminating the static \texttt{ALECE} Selinger DP latency cliff.
    \item \textbf{Comprehensive Evaluation Across 7 Architectures, 23 Snapshots, and DuckDB 2.0.1 Execution (Section~\ref{sec:exp}):} Across 7 QD and DD architectures over static and multi-ratio insertion, deletion, and mixed-update snapshots on \texttt{STATS} and 36.2M-row \texttt{IMDB} (including non-star cyclic/multi-key QD joins and \texttt{JOB-light} / \texttt{JOB-light-ranges}), our framework wins or ties on $143/153$ ($93.5\%$) tasks against warm/catalog-refreshed baselines and $89.5\%$--$98.0\%$ against continual learning (\texttt{LIMAO}, \texttt{AlphaEdit}, \texttt{ExpReplay}, \texttt{DDUp}), while delivering the lowest aggregate \texttt{DuckDB 2.0.1} latency ($449.12\text{s}$ vs.\ $457.59\text{s}$--$496.93\text{s}$ pure SQL on \texttt{IMDB}; $40.17\text{s}$ vs.\ $40.46\text{s}$--$44.85\text{s}$ total E2E on \texttt{STATS}). Local GPU compute runs in $0.63\text{s}$--$3.76\text{s}$ on QD models ($15.4\times$--$49.5\times$ warm / $1.48\times$--$1.95\times$ cold-start wall-clock speedup over full QD retraining on \texttt{IMDB}) and $48.99\text{s}$ on \texttt{IMDB DistJoin-MADE} ($17.9\times$ warm / $10.7\times$ cold-start speedup over $878.7\text{s}$ retraining), and zero-API cached program replay across all $105$ dynamic QD drift tasks requires $0\text{s}$ API latency.
\end{itemize}

\section{Related Work}\label{sec:related}

\subsection{Learned Cardinality Estimation}
Learned cardinality estimators fall into query-driven and data-driven paradigms~\cite{wang2021ready,han2021cardinality}. Query-driven (QD) models treat cardinality estimation as supervised regression from query plans or predicate sets to cardinalities. MSCN~\cite{kipf2019mscn} encodes table, join, and predicate sets through multi-set pooling; LW-NN~\cite{dutt2019selectivity} combines lightweight range features with neural regressors; QueryFormer~\cite{zhao2022queryformer} introduces tree-structured attention over physical plan nodes; and ALECE~\cite{li2023alece} couples dynamic per-attribute histograms with cross-attention between query predicates and data summaries. Graph and pretrained extensions further represent join schemas via message-passing networks or cross-database encoders~\cite{marcus2019neo,sun2019end,hilprecht2022zeroshot,zeng2024price,zhu2025code}. While QD estimators support arbitrary join graphs at sub-millisecond inference cost, they suffer severe long-tail errors on rare predicate conjunctions and become stale whenever base tables change.

Data-driven (DD) estimators learn unsupervised joint data distributions directly from base tables or join samples, complemented by dynamic distinct-value sketches~\cite{wang2024halfxor}. Sum-product networks such as DeepDB~\cite{hilprecht2020deepdb} and FLAT~\cite{zhu2021flat} decompose attributes via conditional independence, whereas deep autoregressive density models such as Naru~\cite{yang2019naru} and NeuroCard~\cite{yang2020neurocard} employ MADE~\cite{germain2015made} or causal Transformers to capture intra- and cross-table correlations. To avoid outer-join materialization explosion, FactorJoin~\cite{wu2023factorjoin} and recent multi-table autoregressive join estimators~\cite{kim2024asm} factorize join cardinalities into per-table distributions over join-key domains contracted at query time. However, adapting per-table autoregressive weights to multi-table join errors has remained intractable without expensive multi-epoch retraining because each table model is trained in isolation via single-table negative log-likelihood rather than end-to-end join Q-error. Our differentiable star-join contraction graph bridges this gap in closed form.

\subsection{Drift Adaptation and Continual Learning for CardEst}
Maintaining learned estimators under data updates has attracted growing interest in VLDB, SIGMOD, and TKDE. Native refresh mechanisms update auxiliary data summaries—such as refreshing dynamic histograms in ALECE~\cite{li2023alece} or table sketches in LW-NN~\cite{dutt2019selectivity}—without altering neural weights; when attribute cross-correlations drift, frozen neural layers systematically miscalibrate. Continual learning baselines adapt plasticity-stability regularizers such as Experience Replay, $L^2$-SP~\cite{li2018explicit}, LoRA~\cite{hu2022lora}, and EWC~\cite{kirkpatrick2017ewc} to SQL streams. Purpose-built database maintenance frameworks include Warper~\cite{li2022warper}, workload-shift modeling~\cite{wu2024shifting}, DDUp~\cite{kurmanji2023ddup}, which detects distribution drift and distills updated query labels via incremental gradient updates, and LIMAO~\cite{zhang2025limao}, which orchestrates lifelong modular learned query optimization with selective memory retention. Despite architectural refinements, all SGD-based maintenance frameworks share two structural limitations: (i) iterative backpropagation over small drift buffers induces representation interference that degrades well-estimated anchor queries, and (ii) multi-epoch optimization incurs tuning sensitivity without guaranteeing physical plan stability~\cite{negi2021flowloss}.

\subsection{Closed-Form Model Editing and LLM-Assisted DBMSs}
In natural language processing, locate-and-edit methods modify factual associations in pretrained Transformers without full fine-tuning. ROME~\cite{meng2022rome} applies a rank-1 update to a single feed-forward projection; MEMIT~\cite{meng2023memit} distributes rank-1 updates across consecutive MLP layers; and AlphaEdit~\cite{fang2025alphaedit} projects weight perturbations onto the null space of preserved hidden input covariances. Directly applying NLP model-editing methods to learned cardinality estimators fails for three domain-fundamental reasons: (1) compact cardinality backbones have hidden widths $d_{\mathrm{in},\ell} \in [64, 256] \le n_a$, so layer-local input-covariance null-space projection collapses controllable directions and distorts continuous selectivity curves; (2) autoregressive density estimators rely on strict binary causal masks $M_\ell$ that unmasked covariance projections violate; and (3) query optimizers require SQL physical invariants—superset monotonicity, bounded anchor physical severity, and sub-plan rank stability—absent from NLP editing.

Concurrently, LLMs have been explored for database knob tuning and diagnosis~\cite{lao2024gptuner,zhou2024dbot}. Rather than prompting an LLM to emit heuristic SQL hints, our framework uses an AST-verified LLM agent to inspect live Jacobian spectra and parameterize closed-form functional Schur-complement programs verified inside a deterministic physical safety sandbox—programs that can subsequently be cached and replayed offline with zero API latency.

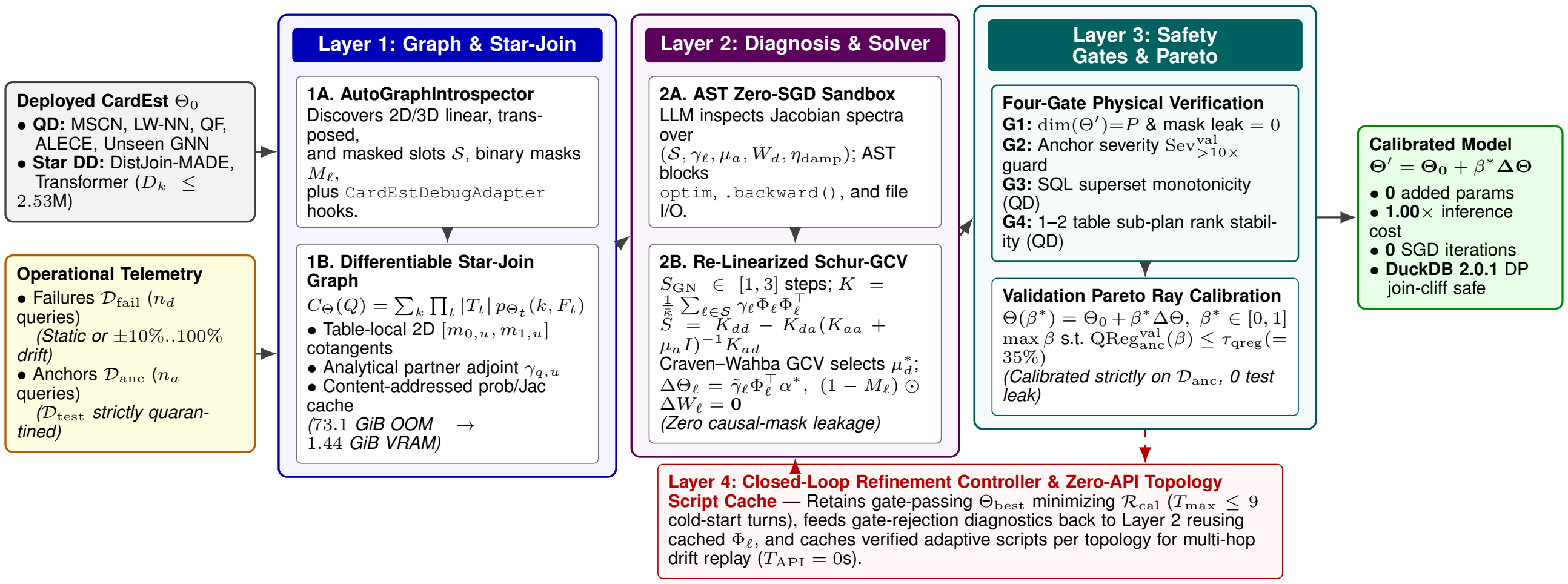
\begin{figure*}[!t]
\centering
\resizebox{0.935\textwidth}{!}{%
\begin{tikzpicture}[
    font=\sffamily\scriptsize,
    >=Latex,
    node distance=0.24cm and 0.52cm,
    io/.style={draw=black!75, rounded corners=3pt, thick, align=left, inner sep=4.5pt},
    layerbg/.style={rounded corners=3.5pt, thick, inner sep=5.2pt},
    layerhdr/.style={font=\sffamily\bfseries\footnotesize, text=white, rounded corners=2pt, align=center, inner xsep=5pt, inner ysep=3.0pt},
    subbox/.style={draw=black!55, fill=white, rounded corners=2pt, thin, align=left, inner sep=4.2pt, font=\sffamily\scriptsize},
    gatebox/.style={draw=teal!75!black, fill=teal!4, rounded corners=2pt, semithick, align=left, inner sep=4.2pt, font=\sffamily\scriptsize},
    arr/.style={->, thick, draw=black!75},
    darr/.style={->, thick, dashed, draw=red!72!black}
]

\node[layerhdr, fill=blue!72!black, text width=4.00cm] (L1hdr) {Layer 1: Graph \& Star-Join};

\node[subbox, text width=3.94cm, below=0.18cm of L1hdr] (L1a) {
    \textbf{1A. AutoGraphIntrospector}\\[1pt]
    Discovers 2D/3D linear, transposed,\\
    and masked slots $\mathcal{S}$, binary masks $M_\ell$,\\
    plus \texttt{CardEstDebugAdapter} hooks.
};

\node[subbox, text width=3.94cm, below=0.22cm of L1a] (L1b) {
    \textbf{1B. Differentiable Star-Join Graph}\\[2pt]
    \mbox{$\textstyle C_\Theta(Q)=\sum_{k}\prod_{t}|T_t|\,p_{\Theta_t}(k,F_t)$}\\[2pt]
    $\bullet$ Table-local 2D $[m_{0,u},m_{1,u}]$ cotangents\\
    $\bullet$ Analytical partner adjoint $\gamma_{q,u}$\\
    $\bullet$ Content-addressed prob/Jac cache\\
    \emph{($73.1\text{ GiB OOM}\rightarrow 1.44\text{ GiB VRAM}$)}
};

\node[layerhdr, fill=violet!72!black, text width=3.86cm, right=0.58cm of L1hdr] (L2hdr) {Layer 2: Diagnosis \& Solver};

\node[subbox, text width=3.80cm, below=0.18cm of L2hdr] (L2a) {
    \textbf{2A. AST Zero-SGD Sandbox}\\[1pt]
    LLM inspects Jacobian spectra over\\
    $(\mathcal{S},\gamma_\ell,\mu_a,W_d,\eta_{\mathrm{damp}})$; AST blocks\\
    \texttt{optim}, \texttt{.backward()}, and file I/O.
};

\node[subbox, text width=3.80cm, below=0.22cm of L2a] (L2b) {
    \textbf{2B. Re-Linearized Schur-GCV}\\[1pt]
    $S_{\mathrm{GN}}\in[1,3]$ steps; $K = \frac{1}{\bar{\kappa}}\sum_{\ell\in\mathcal{S}}\gamma_\ell \Phi_\ell\Phi_\ell^\top$\\
    $S = K_{dd} - K_{da}(K_{aa}+\mu_a I)^{-1}K_{ad}$\\
    Craven--Wahba GCV selects $\mu_d^*$;\\
    $\Delta\Theta_\ell = \tilde{\gamma}_\ell \Phi_\ell^\top \alpha^*,\;(1-M_\ell)\odot\Delta W_\ell=\mathbf{0}$\\
    \emph{(Zero causal-mask leakage)}
};

\node[layerhdr, fill=teal!76!black, text width=4.06cm, right=0.58cm of L2hdr] (L3hdr) {Layer 3: Safety Gates \& Pareto};

\node[gatebox, text width=4.00cm, below=0.18cm of L3hdr] (L3a) {
    \textbf{Four-Gate Physical Verification}\\[1pt]
    \textbf{G1:} $\dim(\Theta'){=}P$ \& mask leak $=0$\\
    \textbf{G2:} Anchor severity $\mathrm{Sev}_{>10\times}^{\mathrm{val}}$ guard\\
    \textbf{G3:} SQL superset monotonicity (QD)\\
    \textbf{G4:} 1--2 table sub-plan rank stability (QD)
};

\node[subbox, draw=teal!72!black, text width=4.00cm, below=0.22cm of L3a] (L3b) {
    \textbf{Validation Pareto Ray Calibration}\\[1pt]
    $\Theta(\beta^*) = \Theta_0 + \beta^*\Delta\Theta,\;\beta^*\in[0,1]$\\
    $\max\beta\;\text{s.t.}\;\mathrm{QReg}_{\mathrm{anc}}^{\mathrm{val}}(\beta)\le\tau_{\mathrm{qreg}} (=35\%)$\\
    \emph{(Calibrated strictly on $\mathcal{D}_{\mathrm{anc}}$, 0 test leak)}
};

\begin{pgfonlayer}{background}
    \node[layerbg, fill=blue!4, draw=blue!65!black, fit=(L1hdr)(L1a)(L1b)] (L1bg) {};
    \node[layerbg, fill=violet!4, draw=violet!65!black, fit=(L2hdr)(L2a)(L2b)] (L2bg) {};
    \node[layerbg, fill=teal!4, draw=teal!70!black, fit=(L3hdr)(L3a)(L3b)] (L3bg) {};
\end{pgfonlayer}

\node[subbox, draw=red!68!black, fill=red!3, text width=8.46cm, below=0.28cm of {$(L2bg.south)!0.5!(L3bg.south)$}] (L4box) {
    \textbf{\textcolor{red!72!black}{Layer 4: Closed-Loop Refinement Controller \& Zero-API Topology Script Cache}} --- Retains gate-passing $\Theta_{\mathrm{best}}$ minimizing $\mathcal{R}_{\mathrm{cal}}$ ($T_{\max}\le 9$ cold-start turns), feeds gate-rejection diagnostics back to Layer 2 reusing cached $\Phi_\ell$, and caches verified adaptive scripts per topology for multi-hop drift replay ($T_{\mathrm{API}}=0\text{s}$).
};

\node[io, fill=gray!10, text width=3.18cm, left=0.56cm of L1a] (models) {
    \textbf{Deployed CardEst $\Theta_0$}\\[2pt]
    $\bullet$ \textbf{QD:} MSCN, LW-NN, QF,\\
    \hspace{5pt} ALECE, Unseen GNN\\
    $\bullet$ \textbf{Star DD:} DistJoin-MADE,\\
    \hspace{5pt} Transformer ($D_k \le 2.53\text{M}$)
};

\node[io, fill=orange!10!yellow!12, draw=orange!72!black, text width=3.18cm, left=0.56cm of L1b] (queries) {
    \textbf{Operational Telemetry}\\[2pt]
    $\bullet$ Failures $\mathcal{D}_{\mathrm{fail}}$ ($n_d$ queries)\\
    \hspace{5pt} \emph{(Static or $\pm 10\%..100\%$ drift)}\\
    $\bullet$ Anchors $\mathcal{D}_{\mathrm{anc}}$ ($n_a$ queries)\\
    \hspace{5pt} \emph{($\mathcal{D}_{\mathrm{test}}$ strictly quarantined)}
};

\node[io, fill=green!9!white, draw=green!55!black, text width=2.55cm, right=0.56cm of L3bg] (out) {
    \textbf{Calibrated Model}\\[1pt]
    $\mathbf{\Theta' = \Theta_0 + \beta^*\Delta\Theta}$\\[3pt]
    $\bullet$ \textbf{0} added params\\
    $\bullet$ \textbf{1.00$\times$} inference cost\\
    $\bullet$ \textbf{0} SGD iterations\\
    $\bullet$ \textbf{DuckDB 2.0.1} DP\\
    \hspace{5pt} join-cliff safe
};

\draw[arr] (models.east) -- (models.east -| L1bg.west);
\draw[arr] (queries.east) -- (queries.east -| L1bg.west);
\draw[arr] (L1a.south) -- (L1b.north);
\draw[arr] (L1bg.east) -- (L2bg.west);
\draw[arr] (L2a.south) -- (L2b.north);
\draw[arr] (L2bg.east) -- (L3bg.west);
\draw[arr] (L3a.south) -- (L3b.north);
\draw[arr] (L3bg.east) -- (out.west);

\draw[darr] (L3bg.south) -- (L3bg.south |- L4box.north);
\draw[darr] (L2bg.south |- L4box.north) -- (L2bg.south);

\end{tikzpicture}%
}
\caption{Four-layer in-place weight-space surgery architecture for zero-SGD repair of QD and star-join DD cardinality estimators ($\tau_{\mathrm{qreg}}=35\%$).}
\label{fig:arch}
\end{figure*}


\makeatletter
\@ifundefined{proposition}{\newtheorem{proposition}{Proposition}}{}
\@ifpackageloaded{algpseudocode}{%
  \providecommand{\REQUIRE}{\Require}%
  \providecommand{\ENSURE}{\Ensure}%
  \providecommand{\STATE}{\State}%
  \providecommand{\FOR}[1]{\For{#1}}%
  \providecommand{\ENDFOR}{\EndFor}%
  \providecommand{\IF}[1]{\If{#1}}%
  \providecommand{\ELSIF}[1]{\ElsIf{#1}}%
  \providecommand{\ELSE}{\Else}%
  \providecommand{\ENDIF}{\EndIf}%
  \providecommand{\RETURN}{\State \Return}%
}{}
\makeatother

\section{Problem Formulation and Failure Analysis}
\label{sec:problem}

This section unifies query-driven and star-join data-driven learned cardinality estimators under a differentiable computational-graph abstraction, formalizes the post-deployment in-place maintenance problem across static long-tail and data-drift regimes, and characterizes the structural failure modes of existing maintenance paradigms.

\subsection{Unified Computational-Graph Formulation of Learned Cardinality Estimation}
\label{sec:unified_formulation}

Consider a relational database snapshot $\mathcal{B} = \{T_1, \dots, T_M\}$ comprising $M$ base tables with catalog row counts $|T_t| \ge 1$. A SQL join query $Q = (\mathcal{T}(Q), \mathcal{J}(Q), \mathcal{F}(Q))$ specifies a participating table subset $\mathcal{T}(Q) \subseteq \{1, \dots, M\}$, equi-join predicates $\mathcal{J}(Q)$, and per-table filter conjunctions $F_t(Q) \subseteq \mathcal{F}(Q)$ for each $t \in \mathcal{T}(Q)$. Let $c(Q) = \max(1, |Q(\mathcal{B})|)$ denote the true result cardinality and $\hat{c}(Q) \ge 1$ denote an estimator's predicted cardinality. Estimation accuracy is evaluated by the multiplicative Q-error:
\begin{equation}
\label{eq:qerror}
Q(c, \hat{c}) = \max\!\left(\frac{c}{\hat{c}},\, \frac{\hat{c}}{c}\right) \ge 1, \quad c, \hat{c} \ge 1.
\end{equation}

Any parameterized neural cardinality estimator with weights $\Theta \in \mathbb{R}^P$ can be expressed as an end-to-end differentiable computational graph $f_\Theta : Q \mapsto z(Q) \in \mathbb{R}$ composed with a monotone output link $\psi : \mathbb{R} \to [1, \infty)$:
\begin{equation}
\label{eq:unified_link}
\hat{c}_\Theta(Q) =
\begin{cases}
\max\!\big(1, \exp(z(Q))\big), & \text{log link}, \\
\max\!\big(1, \exp(L_{\max}\sigma(z(Q)))\big), & \text{logit link},
\end{cases}
\end{equation}
where $\sigma(z) = (1 + e^{-z})^{-1}$ and $L_{\max} > 0$ denotes a fixed log-cardinality ceiling (e.g., $L_{\max}=28$ on \texttt{STATS} and $30$ on \texttt{IMDB}, comfortably exceeding post-insertion cardinalities). Under the direct log link, target scalars satisfy $z^*(Q) = \ln c(Q)$; under the normalized logit link, normalized log-targets $\tilde{y}^*(Q) = \frac{1}{L_{\max}}\ln c(Q)$ are clipped to $[\epsilon_y^{\mathrm{tgt}}, 1 - \epsilon_y^{\mathrm{tgt}}]$ ($\epsilon_y^{\mathrm{tgt}} = 10^{-4}$; forward graph clipping uses $\epsilon_y^{\mathrm{fwd}} = 10^{-5}$) so boundary cardinalities $c(Q)=1$ map to finite target logits $z^*(Q) = \ln \frac{y^*}{1 - y^*}$. Both dominant cardinality estimation families instantiate Eq.~\eqref{eq:unified_link}:

\textbf{1) Query-Driven (QD) Estimators:} QD architectures learn a supervised regression mapping $f_\Theta(Q) \mapsto z(Q)$ over arbitrary join topologies (including multi-attribute chain and cyclic joins), spanning five computational-graph structures:
(i) multi-set pooling networks (\texttt{MSCN}~\cite{kipf2019mscn}), encoding table, join, and filter sets as 3D tensors $[B, T, d]$ prior to masked mean pooling and 2D MLP readout;
(ii) lightweight range-selectivity networks (\texttt{LW-NN}~\cite{dutt2019selectivity});
(iii) plan-tree Transformers (\texttt{QueryFormer}~\cite{zhao2022queryformer}) applying tree-biased self-attention over physical operator nodes;
(iv) cross-attention dynamic-histogram hybrids (\texttt{ALECE}~\cite{li2023alece}) attending query predicates over database histogram tokens; and
(v) edge-aware gated message-passing graph neural networks (\texttt{GNN-CardEst}), propagating table-node states across join edges via $\mathrm{SiLU}$ message projections, $\mathrm{Sigmoid}$ update gates, \texttt{LayerNorm}, and soft-attention pooling.

\textbf{2) Data-Driven (DD) Autoregressive Star-Join Estimators:} Multi-table DD estimators (\texttt{DistJoin-MADE}~\cite{germain2015made,yang2020neurocard,wu2023factorjoin} and \texttt{DistJoin-Transformer}~\cite{yang2020neurocard,wu2023factorjoin}) partition parameters $\Theta = \{\Theta_t\}_{t=1}^M$ across per-table conditional autoregressive density networks over radix-factorized attribute subcolumns. For \emph{single-equivalence-class star or clique equi-joins} sharing a global discretized join-key dictionary $\mathcal{K} = \{0, \dots, D_k - 1\}$ (e.g., $D_k = 2{,}529{,}038$ distinct \texttt{movie\_id} keys on 36.2M-row \texttt{IMDB}, or \texttt{post\_id} on \texttt{STATS-postid}), each table $t \in \mathcal{T}(Q)$ with table-local active key support $\mathcal{K}_t \subseteq \mathcal{K}$ ($D_{k,t} = |\mathcal{K}_t|$) evaluates the \emph{joint} filter-and-key probability mass $p_{\Theta_t}(k, F_t(Q)) = \Pr_{\Theta_t}(K_t = k \land F_t(Q))$ for $k \in \mathcal{K}_t$ (and $0$ for $k \notin \mathcal{K}_t$). Under conditional independence given the shared join key, star-join cardinality is contracted over $\mathcal{K}$:
\begin{equation}
\label{eq:dd_join_card}
\begin{aligned}
\hat{c}_\Theta(Q) &= \max\!\left(1,\, C_\Theta(Q)\right), \\
C_\Theta(Q) &= \sum_{k=0}^{D_k - 1} \prod_{t \in \mathcal{T}(Q)} |T_t|\, p_{\Theta_t}\!\big(k, F_t(Q)\big).
\end{aligned}
\end{equation}
Applying the clipped logit map to $\hat{c}_\Theta(Q)$ yields the scalar differentiable output $z(Q)$, unifying QD regression graphs and DD star-join contractions under one scalar-output interface.

\subsection{In-Place Post-Deployment Maintenance Problem}
\label{sec:maintenance_problem}

Once a checkpoint $\Theta_0 \in \mathbb{R}^P$ is deployed on an initial database snapshot $\mathcal{B}_0$, severe estimation errors arise under two operational settings. First, under a \emph{static workload} (\texttt{0\%} drift), long-tail failures emerge on high-selectivity conjunctive filters, skewed fanouts, and domain boundaries. Second, under \emph{data drift} (\emph{distribution shift}), tuple modifications specified by a \emph{data update ratio} (or \emph{data modification ratio}) alter table distributions across \emph{pure insertion} (\texttt{+10\%} to \texttt{+100\%}), \emph{pure deletion} (\texttt{-10\%} to \texttt{-70\%} on \texttt{STATS}; \texttt{-10\%} to \texttt{-50\%} on \texttt{IMDB}), and \emph{mixed update} (\texttt{20\%}, \texttt{50\%}, \texttt{80\%}) workloads. Although catalog row counts $|T_t|$ and 1D attribute marginals refresh upon ingestion, neural weights $\Theta_0$ retain stale intra- and cross-table correlations.

At maintenance time, the DBMS provides two operational telemetry sets strictly disjoint from the holdout test workload $\mathcal{D}_{\mathrm{test}}$, i.e., $(\mathcal{D}_{\mathrm{fail}} \cup \mathcal{D}_{\mathrm{anc}}) \cap \mathcal{D}_{\mathrm{test}} = \emptyset$:
\begin{enumerate}
\item A \emph{diagnostic failure set} $\mathcal{D}_{\mathrm{fail}} = \{(Q_i, c_i)\}_{i=1}^{n_d}$ ($n_d = |\mathcal{D}_{\mathrm{fail}}|$) capturing observed high-error queries from execution feedback; and
\item A \emph{validation anchor set} $\mathcal{D}_{\mathrm{anc}} = \{(Q_j^{\mathrm{anc}}, c_j^{\mathrm{anc}})\}_{j=1}^{n_a}$ ($n_a = |\mathcal{D}_{\mathrm{anc}}|$) representing well-estimated operational queries ($Q_0 \le 2.0$) protected against regression.
\end{enumerate}

Given $\Theta_0$, $\mathcal{D}_{\mathrm{fail}}$, and $\mathcal{D}_{\mathrm{anc}}$, the \emph{in-place post-deployment maintenance problem} seeks a parameter displacement $\Delta\Theta \in \mathbb{R}^P$ forming $\Theta' = \Theta_0 + \Delta\Theta$:
\begin{equation}
\label{eq:maintenance_obj}
\begin{aligned}
\min_{\Delta\Theta \in \mathbb{R}^P} \quad & \mathcal{R}_{\mathrm{cal}}(\Theta_0 + \Delta\Theta;\, \mathcal{D}_{\mathrm{fail}}, \mathcal{D}_{\mathrm{anc}}) \\
\text{s.t.} \quad & \dim(\Theta_0 + \Delta\Theta) = \dim(\Theta_0) = P, \\
& (1 - M_\ell) \odot \Delta W_\ell = \mathbf{0}, \quad \forall \ell \in \mathcal{L}_{\mathrm{mask}}, \\
& \mathrm{QReg}_{\mathrm{anc}}^{\mathrm{val}}(\Theta_0 + \Delta\Theta) \le \tau_{\mathrm{qreg}},
\end{aligned}
\end{equation}
where candidate checkpoints prior to ray scaling pass physical safety gates $\mathcal{G}_{1:4}$. Problem~\eqref{eq:maintenance_obj} enforces four production properties:
(i) \emph{zero architectural expansion} ($0$ added parameters, $1.00\times$ inference latency);
(ii) \emph{zero structural or causal mask leakage} across all masked layers $\ell \in \mathcal{L}_{\mathrm{mask}}$ carrying binary masks $M_\ell \in \{0,1\}^{d_{\mathrm{out},\ell} \times d_{\mathrm{in},\ell}}$ (such as \texttt{MaskedLinear} in \texttt{MADE}~\cite{germain2015made});
(iii) \emph{zero iterative SGD} ($0$ optimizer steps and $0$ epoch loops); and
(iv) \emph{explicit validation-anchor budget control} under $\tau_{\mathrm{qreg}}$.

\subsection{Structural Failure Analysis of Existing Paradigms}
\label{sec:failure_analysis}

Existing maintenance and model-editing paradigms violate key structural requirements of Problem~\eqref{eq:maintenance_obj}:

\textbf{1) Gradient Interference in Iterative SGD Fine-Tuning:} Continual fine-tuning approaches (\texttt{ExpReplay\_Adam}, \texttt{EWC\_Adam}~\cite{kirkpatrick2017ewc}, \texttt{DDUp}~\cite{kurmanji2023ddup}, and \texttt{LIMAO}~\cite{zhang2025limao}) apply stochastic gradient updates over tens of iterations. Within shared projection layers and pooling bottlenecks, failure gradients $g_{\mathrm{fail}} = \nabla_\Theta \mathcal{L}(\mathcal{D}_{\mathrm{fail}})$ and anchor gradients $g_{\mathrm{anc}} = \nabla_\Theta \mathcal{L}(\mathcal{D}_{\mathrm{anc}})$ frequently exhibit negative cosine alignment ($\langle g_{\mathrm{fail}}, g_{\mathrm{anc}} \rangle < 0$) and severe norm imbalance. Diagonal quadratic penalties such as \texttt{EWC}~\cite{kirkpatrick2017ewc} discard off-diagonal parameter couplings in the Gauss-Newton Hessian, permitting severe drift along unpenalized anchor directions.

\textbf{2) Hidden-Subspace Collapse and Join Blindness in NLP Model Editing:} Closed-form factual editors (\texttt{ROME}~\cite{meng2022rome}, \texttt{MEMIT}~\cite{meng2023memit}, and \texttt{AlphaEdit}~\cite{fang2025alphaedit}) treat a Transformer FFN matrix as an associative memory over localized subject tokens. Transferring this formulation to cardinality estimators fails on three counts. First, selectivity in set networks, cross-attention histograms, message-passing GNNs, and star-join contractions is distributed across variable-length 3D token sets rather than isolated at one subject token. Second, layer-local input-covariance null-space projection~\cite{fang2025alphaedit} enforces $\Delta W_\ell X_{\mathrm{anc}} = \mathbf{0}$ on the $d_{\mathrm{in},\ell}$-dimensional layer input matrix $X_{\mathrm{anc}}$, imposing $n_a \cdot d_{\mathrm{out},\ell}$ hidden-vector constraints rather than $n_a$ scalar output constraints. In compact cardinality estimators where $d_{\mathrm{in},\ell} \in [64, 256]$ and $n_a \ge 120$, $\mathrm{rank}(X_{\mathrm{anc}}) = d_{\mathrm{in},\ell}$ collapses $\ker(X_{\mathrm{anc}}^\top) = \{\mathbf{0}\}$, extinguishing diagnostic controllability. Third, single-table NLP editors cannot differentiate through the multi-table star-join contraction in Eq.~\eqref{eq:dd_join_card} or preserve binary autoregressive masks.

\textbf{3) Selinger DP Join-Order Phase Transitions Under Uncalibrated Anchor Drift:} Cost-based SQL optimizers use Selinger-style dynamic programming (DP)~\cite{selinger1979access} to assemble physical join trees bottom-up from estimated 1-table scan and 2-table sub-join cardinalities. Because physical operator cost functions intersect along piecewise boundaries, uncalibrated perturbations on anchor queries or 1--2 table sub-plans can invert relative sub-plan rankings, triggering discontinuous join-order phase transitions that inflate physical SQL execution time $T_{\mathrm{exec}}$ despite lower full-query Q-error.

\section{In-Place Weight-Space Surgery Framework}
\label{sec:framework}

Fig.~\ref{fig:arch} overviews our four-layer \emph{in-place weight-space surgery} architecture:
(1) \emph{Layer 1} (Section~\ref{sec:layer1}) pairs a \emph{zero-annotation computational-graph introspector} with a \emph{unified differentiable star-join graph} to expose QD and star-join DD estimators through a memory-bounded differentiable interface;
(2) \emph{Layer 2} (Section~\ref{sec:layer2}) combines an AST-verified Zero-SGD sandbox with a re-linearized \emph{functional Schur-complement GCV solver} to compute mask-preserving multi-layer updates orthogonal to validation anchors;
(3) \emph{Layer 3} (Section~\ref{sec:layer3}) enforces physical invariants via a \emph{four-gate physical safety sandbox} and \emph{Pareto anchor-budget ray calibration} ($\tau_{\mathrm{qreg}}=35\%$); and
(4) \emph{Layer 4} (Section~\ref{sec:layer4}) orchestrates closed-loop multi-step candidate refinement and cached zero-API replay.

\subsection{Layer 1: Graph Introspection and Star-Join Contraction}
\label{sec:layer1}

\textbf{Motivation and Adapter Boundary:} Supporting heterogeneous neural estimators requires separating neural graph introspection from SQL query featurization. In our implementation, \texttt{AutoGraphIntrospector} discovers editable weight operators directly from raw PyTorch \texttt{nn.Module} graphs with zero manual layer annotations (demonstrated zero-shot on \texttt{GNN-CardEst} via \texttt{UniversalGraphAdapter}), while a lightweight query-level \texttt{CardEstDebugAdapter} protocol supplies model-family query featurization hooks (needed on QD models to re-encode predicate-dropped counterfactual supersets and 1--2 table sub-plans, and on DD models to expose categorical output-logit metadata). Second, differentiating Eq.~\eqref{eq:dd_join_card} naively across $n \le 200$ multi-table \texttt{IMDB} queries over $D_k = 2.53 \times 10^6$ join keys exhausts $>73\text{ GiB}$ of GPU VRAM due to 2D conditional subcolumn expansion and retained multi-table autograd graphs.

\textbf{Zero-Annotation Computational-Graph Introspector:} Given a PyTorch \texttt{nn.Module}, \texttt{AutoGraphIntrospector} extracts a structural intermediate representation without symbolic \texttt{torch.fx} tracing restrictions. First, a static scan identifies all parameterized 2D affine projections $\mathcal{L} = \{\ell_1, \dots, \ell_L\}$, normalizing standard projections ($W_\ell \in \mathbb{R}^{d_{\mathrm{out},\ell} \times d_{\mathrm{in},\ell}}$), masked autoregressive layers ($W_\ell$ paired with binary mask $M_\ell \in \{0,1\}^{d_{\mathrm{out},\ell} \times d_{\mathrm{in},\ell}}$ and masked-weight cache invalidation hooks), and transposed 1D convolutions into unified \texttt{(out, in)} slot descriptors $(W_\ell, b_\ell, M_\ell)$, while quarantining discrete input-lookup \texttt{nn.Embedding} tables during Jacobian tracing (categorical DD \emph{output} embeddings \texttt{embeddings\_out} are handled separately during catalog marginal calibration in Section~\ref{sec:layer2}). Second, a \texttt{torch.no\_grad()} forward trace over a small probe batch ($|\mathcal{Q}_{\mathrm{probe}}| \le 12$) attaches temporary hooks to record live input and output tensors $(X_\ell, Z_\ell)$, establishing topological execution order, 3D pre-pooling $[B, T, d_{\mathrm{in},\ell}]$ versus 2D post-pooling $[B, d_{\mathrm{in},\ell}]$ tensor ranks, $3\text{D} \to 2\text{D}$ aggregation boundaries, and nonlinear couplings $\ell_{\mathrm{pre}} \to \phi \to \ell_{\mathrm{post}}$ verified on live tensors via
\begin{equation}
\label{eq:act_coupling}
\left\| \phi(Z_{\ell_{\mathrm{pre}}}) - X_{\ell_{\mathrm{post}}} \right\|_\infty < 10^{-4},
\end{equation}
for $\phi \in \{\mathrm{ReLU}, \mathrm{GELU}, \mathrm{SiLU}, \tanh, \sigma\}$.

\textbf{Unified Differentiable Star-Join Graph:} For star-join DD estimators, \texttt{MultiTableJoinGraphModule} wraps per-table density networks $\{f_{\Theta_t}\}_{t=1}^M$ (\texttt{DistJoin-MADE} or \texttt{DistJoin-Transformer}) into a single differentiable module computing $z(Q)$ from Eq.~\eqref{eq:dd_join_card}. Each table $t_u$ with unfiltered 2-subcolumn radix-factorized join keys over its table-local active key domain $\{0, \dots, D_{k,u} - 1\}$ ($D_{k,u} = |\mathcal{K}_{t_u}| \le D_k$) maps local key index $k_{\mathrm{loc}} \in \{0, \dots, D_{k,u}-1\}$ to radix subcolumns $(k_0, k_1) \in \{0, \dots, m_{0,u}-1\} \times \{0, \dots, m_{1,u}-1\}$ with $D_{k,u} \le m_{0,u} m_{1,u}$ (on \texttt{IMDB}'s hub table \texttt{title}, $[m_0, m_1] = [457, 5{,}534]$ and $m_0 m_1 = 2{,}529{,}038 = D_k$). In \texttt{DistJoin-MADE}, 2D Adaptive Nonlinear Probability Modulation (ANPM~\cite{wu2023factorjoin}, which modulates the second key subcolumn's conditional logits via learned offset layers conditioned on the first key subcolumn) produces a 2D conditional table $U_{1,u} \in \mathbb{R}^{m_{0,u} \times m_{1,u}}$ alongside $u_{0,u} \in \mathbb{R}^{m_{0,u}}$ (whereas \texttt{DistJoin-Transformer} uses 1D radix-factorized subcolumns $u_{1,u} \in \mathbb{R}^{m_{1,u}}$). Naively flattening $U_{1,u}$ to length $m_{0,u} m_{1,u}$ and broadcasting $u_{0,u} \otimes \mathrm{vec}(U_{1,u})$ allocates $m_0^2 m_1 \approx 1.156 \times 10^9$ \texttt{float32} values ($4.31\text{ GiB}$) per forward pass. Proposition~\ref{prop:join_adjoint} eliminates both Stage-I multi-table autograd retention and 1D ANPM flattening without numerical approximation.

\begin{proposition}[Exact Table-Local Factorized Star-Join Contraction and Analytical Partner-Table Adjoint]
\label{prop:join_adjoint}
Let $\mathcal{Q} = \{Q_1, \dots, Q_n\}$ be a batch of $n$ star-join queries referencing $U = \sum_{t=1}^M U_t$ unique table-predicate evaluations $u = (t_u, F_{t_u})$ with table-local active global-key indices $\mathcal{K}_{t_u} \subseteq \{0, \dots, D_k - 1\}$ ($D_{k,u} = |\mathcal{K}_{t_u}| \le m_{0,u} m_{1,u}$), active key-survival indicator $m_{t_u} \in \{0,1\}^{D_{k,u}}$ ($m_{t_u} \equiv \mathbf{1}$ at $0\%$ deletion), and surviving unfiltered key mass $Z_{t_u}^{\mathrm{act}} = \max(\langle m_{t_u}, p_u(\emptyset) \rangle, \epsilon)$, where query $q$ references multiset $\mathcal{U}(q)$ of unique evaluations. Suppose table $t_u$'s local joint filter-and-key probability over $k_{\mathrm{loc}} \in \{0, \dots, D_{k,u}-1\}$ decomposes as $p_u[k_{\mathrm{loc}}] = \alpha_u\, u_{0,u}[k_0]\, U_{1,u}[k_0, k_1]$, where $u_{0,u} \in \mathbb{R}^{m_{0,u}}$, $U_{1,u} \in \mathbb{R}^{m_{0,u} \times m_{1,u}}$ under 2D ANPM in \texttt{MADE} (or $U_{1,u}[k_0, k_1] \equiv u_{1,u}[k_1]$ for 1D factorized $u_{1,u} \in \mathbb{R}^{m_{1,u}}$ in \texttt{Transformer}), and $\alpha_u = s_{\mathrm{filt},u} \cdot \rho_u(u_{0,u}, U_{1,u}) \in \mathbb{R}$ combines non-key filter selectivity $s_{\mathrm{filt},u}$ with the differentiable valid-domain renormalization ratio $\rho_u = (\sum_{i,j} u_{0,u}[i]U_{1,u}[i,j]) / (\sum_{k_{\mathrm{loc}} < D_{k,u}} u_{0,u}[k_0]U_{1,u}[k_0,k_1])$ ($\rho_u \equiv 1$ when $D_{k,u} = m_{0,u} m_{1,u}$). Define effective table multiplier $\tilde{\tau}_{t_u} = \frac{|T_{t_u}|}{Z_{t_u}^{\mathrm{act}}} m_{t_u} \in \mathbb{R}^{D_{k,u}}$, scattered global vector $f_u \in \mathbb{R}^{D_k}$ by $(f_u)_{\mathcal{K}_{t_u}} = \tilde{\tau}_{t_u} \odot p_u$ (and $0$ elsewhere), $C_q = \sum_{k=0}^{D_k - 1} \prod_{r=1}^{|\mathcal{U}(q)|} f_{\mathcal{U}(q)_r}[k]$, smooth log-link $\tilde{y}_q = \frac{1}{L_{\max}}\ln \max(\epsilon_C, C_q)$ ($\epsilon_C = 10^{-12}$ during tangent tracing; clamped at $1$ at readout), $y_q = \mathrm{clip}(\tilde{y}_q, \epsilon_y^{\mathrm{fwd}}, 1 - \epsilon_y^{\mathrm{fwd}})$, and $z_q = \ln \frac{y_q}{1 - y_q}$. Then:
\begin{enumerate}
\item \emph{Autograd-Free Partner-Table Adjoint:} The exact Stage-I sensitivity $\gamma_{q,u} = \frac{\partial z_q}{\partial p_u} \in \mathbb{R}^{D_{k,u}}$ on table $t_u$'s local active support is given analytically by
\begin{equation}
\label{eq:analytic_gamma}
\begin{aligned}
\gamma_{q,u} &= w_q\, \tilde{\tau}_{t_u} \odot \sum_{r : \mathcal{U}(q)_r = u} \left(\prod_{s \neq r} f_{\mathcal{U}(q)_s}\right)_{\!\mathcal{K}_{t_u}}, \\
w_q &= \frac{\mathbb{I}[C_q > \epsilon_C]\,\mathbb{I}[\tilde{y}_q \in (\epsilon_y^{\mathrm{fwd}}, 1 - \epsilon_y^{\mathrm{fwd}})]}{L_{\max}\, y_q (1 - y_q)\, C_q}.
\end{aligned}
\end{equation}
\item \emph{Table-Local 2D Factorized Stage-II Cotangents:} Zero-padding $\gamma_{q,u} \in \mathbb{R}^{D_{k,u}}$ directly by $m_{0,u} m_{1,u} - D_{k,u}$ (without global $\mathbb{R}^{D_k}$ scattering) and reshaping into table-local $\Gamma_{q,u} \in \mathbb{R}^{m_{0,u} \times m_{1,u}}$, let $g_{q,u} = (\Gamma_{q,u} \odot U_{1,u})\mathbf{1}_{m_{1,u}} \in \mathbb{R}^{m_{0,u}}$. The partial cotangents of $\langle \gamma_{q,u}, p_u \rangle$ with respect to intermediate graph nodes $(\alpha_u, u_{0,u}, U_{1,u})$ are
\begin{equation}
\label{eq:factorized_cotangents}
\begin{aligned}
c_{\alpha,q} &= g_{q,u}^\top u_{0,u}, \qquad c_{u_0,q} = \alpha_u\, g_{q,u}, \\
c_{U_1,q} &=
\begin{cases}
\alpha_u (u_{0,u}\mathbf{1}_{m_{1,u}}^\top) \odot \Gamma_{q,u}, & \text{2D ANPM}, \\
\alpha_u \Gamma_{q,u}^\top u_{0,u}, & \text{1D factorized},
\end{cases}
\end{aligned}
\end{equation}
and backpropagating $(c_{\alpha,q}, c_{u_0,q}, c_{U_1,q})$ simultaneously into single-table outputs $(\alpha_u, u_{0,u}, U_{1,u})$ (including $\alpha_u$'s dependence on $\rho_u$) recovers the exact parameter Jacobian $\frac{\partial z_q}{\partial \Theta_{t_u}}$.
\end{enumerate}
\end{proposition}

\begin{IEEEproof}
Differentiating $z_q = \ln y_q - \ln(1 - y_q)$ with respect to $C_q$ on the interior smooth region $C_q > \epsilon_C \land \tilde{y}_q \in (\epsilon_y^{\mathrm{fwd}}, 1 - \epsilon_y^{\mathrm{fwd}})$ gives $\frac{\partial z_q}{\partial C_q} = w_q$ (and $0$ on $C_q \le \epsilon_C$). Applying the product rule to $C_q = \mathbf{1}_{D_k}^\top \prod_{r=1}^{|\mathcal{U}(q)|} f_{\mathcal{U}(q)_r}$ across all occurrences $\mathcal{U}(q)_r = u$ and restricting via $\frac{\partial (f_u)_k}{\partial (p_u)_{k_{\mathrm{loc}}}} = (\tilde{\tau}_{t_u})_{k_{\mathrm{loc}}} \mathbb{I}[k = (\mathcal{K}_{t_u})_{k_{\mathrm{loc}}}]$ yields Eq.~\eqref{eq:analytic_gamma}. For Stage II, because $p_u[k_{\mathrm{loc}}]$ is indexed directly by local radix coordinates $k_{\mathrm{loc}} = i \cdot m_{1,u} + j < D_{k,u}$ and $\Gamma_{q,u}[i,j] = 0$ for $i \cdot m_{1,u} + j \ge D_{k,u}$, expanding $\langle \gamma_{q,u}, p_u \rangle = \alpha_u \sum_{i=0}^{m_{0,u} - 1}\sum_{j=0}^{m_{1,u} - 1} \Gamma_{q,u}[i,j]\, u_{0,u}[i]\, U_{1,u}[i,j]$ and taking partial derivatives with respect to graph nodes $(\alpha_u, u_{0,u}, U_{1,u})$ yields Eq.~\eqref{eq:factorized_cotangents}; total differentiation through $\alpha_u(s_{\mathrm{filt},u}, u_{0,u}, U_{1,u})$ via standard reverse-mode chain rule completes $\frac{\partial z_q}{\partial \Theta_{t_u}}$.
\end{IEEEproof}

\emph{Active-Key Survival \& Sub-Unit Link Analysis:} Under correlated deletions ($m_{t_u}[k_{\mathrm{loc}}]=0$ on deleted primary/foreign keys), dividing $|T_{t_u}|$ by surviving mass $Z_{t_u}^{\mathrm{act}}$ removes stale probability mass on purged keys prior to weight surgery, while replacing a hard $\max(1, C_q)$ forward clamp with $\epsilon_C = 10^{-12}$ prevents dead zero-Jacobian plateaus ($w_q = 0$) on severely underestimated multi-join queries ($C_q \in (10^{-12}, 1]$).

\textbf{Batched VJP, Adaptive Slot Storage, and Content-Addressed Caching:} Proposition~\ref{prop:join_adjoint} powers three lossless systems optimizations in \texttt{MultiTableJoinGraphModule}:
\begin{enumerate}
\item \emph{Chunked Batched Vector-Jacobian Products (\texttt{\_batched\_vjp}):} For each active unique evaluation $u$, one differentiable single-table forward pass is executed and cotangents $(c_{\alpha,q}, c_{u_0,q}, c_{U_1,q})$ are backpropagated in query chunks $b \le b_{\max}$, preventing $[b, b, m_{0,u}, m_{1,u}]$ tensor materialization.
\item \emph{Adaptive Per-Slot Jacobian Dispatch (\texttt{\_SlotJacobianStore}):} For slot $\ell$ with $T$ token invocations, output cotangents $G_{q,\ell} \in \mathbb{R}^{T \times d_{\mathrm{out},\ell}}$, and bias-augmented inputs $\hat{X}_{u,\ell} \in \mathbb{R}^{T \times d_{\mathrm{aug},\ell}}$ ($p_\ell = d_{\mathrm{out},\ell} d_{\mathrm{aug},\ell}$), the unmasked Jacobian $\tilde{\Phi}_{q,\ell} = G_{q,\ell}^\top \hat{X}_{u,\ell}$ is stored in \texttt{float64} either densely (\texttt{phi}) or as token factors (\texttt{tok}) by minimal memory footprint:
\begin{equation}
\label{eq:tok_phi_dispatch}
\mathrm{rep}(\ell) =
\begin{cases}
\texttt{phi}, & T(d_{\mathrm{out},\ell} + d_{\mathrm{aug},\ell}) > p_\ell, \\
\texttt{tok}, & \text{otherwise}.
\end{cases}
\end{equation}
\item \emph{Content-Addressed Probability and Jacobian Caches (\texttt{\_TableProbCache}, \texttt{\_JacobianTraceCache}):} Keyed by bit-exact parameter and buffer equality (\texttt{torch.equal}) across \texttt{deepcopy} clones, unedited partner tables ($5$ of $6$ tables during single-table \texttt{IMDB} edits) reuse cached probability vectors from a bounded VRAM and pinned-host-RAM LRU cache, reducing active GPU VRAM during 6-table \texttt{IMDB} join tracing from $>73\text{ GiB}$ to $1.44\text{ GiB}$.
\end{enumerate}

\subsection{Layer 2: Static Zero-SGD Sandbox and Re-Linearized Functional Schur-Complement GCV Solver}
\label{sec:layer2}

\textbf{Static Zero-SGD AST Verification, Control Degrees of Freedom, and Cross-Ratio Program Caching:} Within \texttt{WeightSpaceDebugSession}, an LLM agent inspects the \texttt{AutoGraphIntrospector} topology, error quantiles, and catalog 1D marginal drift signals to synthesize Python closed-form weight-surgery scripts (or, in warm-maintenance mode, replays a cached topology script directly at $T_{\mathrm{API}} = 0\text{s}$). Crucially, synthesized scripts do not mutate raw weight tensors arbitrarily; the sandbox namespace exposes strictly four deterministic mathematical primitives (\texttt{trace\_layer\_\allowbreak jacobians\_and\_grams}, \texttt{solve\_\allowbreak schur\_loo\_ridge}, \texttt{synthesize\_\allowbreak subplan\_anchors}, and \texttt{apply\_catalog\_\allowbreak marginal\_\allowbreak calibration\_}), restricting the agent's control degrees of freedom to the tuple
\begin{equation}
\label{eq:sandbox_dof}
\begin{aligned}
\xi = \Big(&\mathcal{S} \subseteq \mathcal{L},\; \{\gamma_\ell > 0\}_{\ell \in \mathcal{S}},\; \mu_a > 0,\; W_d \succ 0, \\
&\eta_{\mathrm{damp}},\; \Delta z_{\max},\; S_{\mathrm{GN}} \in \{1,2,3\}\Big).
\end{aligned}
\end{equation}
Because a synthesized program expresses $\xi$ as an \emph{adaptive function of live runtime diagnostics}—computing single-slot Schur-GCV gain $g_{\mathrm{LOO},\ell}$, effective Jacobian rank, and residual severity on the incoming telemetry buffer rather than hardcoding snapshot-specific constants—a program synthesized once on \texttt{+10\%\_Insert} transfers directly across arbitrary insertion, deletion, and multi-hop mixed-drift ratios with zero API calls. Prior to execution, \texttt{verify\_closed\_form\_sandbox\_ast} performs static abstract-syntax-tree (\texttt{ast.parse}) compliance verification:
(i) whitelisting only numerical modules (\texttt{math}, \texttt{numpy}, \texttt{torch}, \texttt{collections}, \texttt{itertools}, \texttt{functools}, \texttt{gc});
(ii) statically enforcing Zero-SGD by rejecting \texttt{.backward()}, \texttt{.step()}, \texttt{optim}, \texttt{Adam}, \texttt{AdamW}, \texttt{SGD}, \texttt{RMSprop}, or \texttt{LBFGS}; and
(iii) blocking filesystem, subprocess, and reflection calls (\texttt{open}, \texttt{save}, \texttt{load}, \texttt{eval}, \texttt{exec}, \texttt{getattr}, \texttt{setattr}). Verified scripts execute under \texttt{torch.no\_grad()} on an isolated model clone.

\textbf{Multi-Layer Tangent Gram Kernel:} Let $\mathcal{D} = \mathcal{D}_{\mathrm{fail}} \cup \mathcal{D}_{\mathrm{anc}}$ form the batch of $n = n_d + n_a$ maintenance queries, and let $\mathcal{S} \subseteq \mathcal{L}$ denote active editable linear slots. At inner Gauss-Newton re-linearization step $s \in \{1, \dots, S_{\mathrm{GN}}\}$ ($S_{\mathrm{GN}} \in [1, 3]$) around iterate $\Theta^{(s-1)}$ (initialized at $\Theta^{(0)} = \Theta_{\mathrm{base}}$), first-order Taylor expansion gives
\begin{equation}
\label{eq:first_order_lin}
z(\Theta^{(s-1)} + \Delta\Theta) \approx z(\Theta^{(s-1)}) + \sum_{\ell \in \mathcal{S}} \Phi_\ell \Delta\theta_\ell,
\end{equation}
where $\Delta\theta_\ell = \mathrm{vec}(\Delta\Theta_\ell) \in \mathbb{R}^{p_\ell}$, and row $q \in \{1, \dots, n\}$ of the masked per-slot Jacobian $\Phi_\ell \in \mathbb{R}^{n \times p_\ell}$ aggregates token/node invocations $\mathcal{T}_{q,\ell}$ under augmented binary mask $\hat{M}_\ell = [M_\ell, \mathbf{1}_{d_{\mathrm{out},\ell}}]$:
\begin{equation}
\label{eq:masked_jacobian}
(\Phi_\ell)_{q,:} = \mathrm{vec}\!\left(\hat{M}_\ell \odot \tilde{\Phi}_{q,\ell}\right)^\top, \quad
\tilde{\Phi}_{q,\ell} = \sum_{t \in \mathcal{T}_{q,\ell}} g_{q,\ell,t}\,\hat{x}_{q,\ell,t}^\top.
\end{equation}
Assembling per-slot neural tangent Gram matrices~\cite{jacot2018ntk} $K_\ell = \Phi_\ell \Phi_\ell^\top \in \mathbb{R}^{n \times n}$ in \texttt{float64} with positive slot trust-region weights $\{\gamma_\ell > 0\}_{\ell \in \mathcal{S}}$ (by default assigning base weight $1.8$ to 3D pre-pooling slots and $0.7$ to 2D post-pooling slots scaled by $0.4 + g_{\mathrm{LOO},\ell}/50$, where $g_{\mathrm{LOO},\ell}$ is slot $\ell$'s single-slot Schur GCV gain percentage, optionally refined by the diagnostic controller), we normalize globally by $\bar{\kappa} = \max\!\left(\frac{1}{n_d}\mathrm{tr}(K^{\mathrm{raw}}_{dd}),\, 10^{-10}\right)$ where $K^{\mathrm{raw}} = \sum_{\ell \in \mathcal{S}} \gamma_\ell K_\ell$:
\begin{equation}
\label{eq:weighted_gram}
K = \frac{1}{\bar{\kappa}} \sum_{\ell \in \mathcal{S}} \gamma_\ell K_\ell
= \begin{bmatrix} K_{dd} & K_{da} \\ K_{ad} & K_{aa} \end{bmatrix} \in \mathbb{R}^{n \times n}.
\end{equation}
Let $r_d = \eta_{\mathrm{damp}}\,\mathrm{clip}(z^*_d - z_d(\Theta^{(s-1)}), -\Delta z_{\max}, \Delta z_{\max}) \in \mathbb{R}^{n_d}$ denote the damped diagnostic residual (default $\eta_{\mathrm{damp}} \in [0.65, 0.80]$, $\Delta z_{\max} = 4.8$), and let $r_a = \mathrm{clip}(z^{\mathrm{ref}}_a - z_a(\Theta^{(s-1)}), -3, 3) \in \mathbb{R}^{n_a}$ pin the original baseline anchor predictions $z^{\mathrm{ref}}_a = z_a(\Theta_0)$ so steps $s \ge 2$ actively cancel second-order activation-flip drift accumulated in earlier inner steps.

\begin{proposition}[Primal-Dual Equivalence, Functional Schur Complement, and Zero Mask-Leakage Guarantee]
\label{prop:schur_gcv}
Let $W_d = \mathrm{diag}(w_1, \dots, w_{n_d}) \succ 0$ ($\frac{1}{n_d}\sum_{i=1}^{n_d} w_i = 1$) denote diagnostic query weights, $\mu_a > 0$ denote anchor stiffness (default $\mu_a = 4 \times 10^{-4}$), $\tilde{\gamma}_\ell = \gamma_\ell / \bar{\kappa}$, and $\bar{\mu}_d > 0$ denote diagnostic ridge penalty. Consider the primal constrained ridge objective:
\begin{equation}
\label{eq:primal_ridge}
\begin{aligned}
\min_{\{\Delta\theta_\ell\}_{\ell \in \mathcal{S}}} \;
& \frac{1}{2\bar{\mu}_d} \left\| W_d^{1/2}\!\left(\sum_{\ell \in \mathcal{S}} \Phi_{\ell,d}\Delta\theta_\ell - r_d\right) \right\|_2^2 \\
& + \frac{1}{2\mu_a} \left\| \sum_{\ell \in \mathcal{S}} \Phi_{\ell,a}\Delta\theta_\ell - r_a \right\|_2^2 \\
& + \frac{1}{2}\sum_{\ell \in \mathcal{S}} \frac{1}{\tilde{\gamma}_\ell}\|\Delta\theta_\ell\|_2^2.
\end{aligned}
\end{equation}
Then:
\begin{enumerate}
\item \emph{Functional Schur Complement:} Eliminating the anchor dual block reduces the $n \times n$ KKT system to an $n_d \times n_d$ system governed by Schur complement $S$ and effective residual $r_{\mathrm{eff}}$:
\begin{equation}
\label{eq:schur_complement}
\begin{aligned}
S &= K_{dd} - K_{da}(K_{aa} + \mu_a I_{n_a})^{-1} K_{ad}, \\
r_{\mathrm{eff}} &= r_d - K_{da}(K_{aa} + \mu_a I_{n_a})^{-1} r_a.
\end{aligned}
\end{equation}
\item \emph{Craven--Wahba GCV Selection with Noise-Fit Abstention:} Let $\tau_S = \max(\frac{1}{n_d}\mathrm{tr}(S), 10^{-10})$, $\tilde{S} = \frac{1}{\tau_S} W_d^{1/2} S W_d^{1/2}$, $\tilde{r}_{\mathrm{eff}} = W_d^{1/2} r_{\mathrm{eff}}$, null residual $\mathrm{MSE}_0 = \frac{1}{n_d}\|\tilde{r}_{\mathrm{eff}}\|_2^2$, and smoother matrix $H(\mu_d) = \tilde{S}(\tilde{S} + \mu_d I_{n_d})^{-1}$. Evaluating Craven--Wahba GCV~\cite{craven1978gcv} with degrees-of-freedom floor $\delta_{\mathrm{dof}} = 0.10$ over logarithmic grid $\mathcal{M}_d$,
\begin{equation}
\label{eq:gcv_criterion}
\mathrm{GCV}(\mu_d) =
\frac{\frac{1}{n_d}\big\|(I_{n_d} - H(\mu_d))\tilde{r}_{\mathrm{eff}}\big\|_2^2}
{\left[\max\!\left(1 - \frac{1}{n_d}\mathrm{tr}(H(\mu_d)),\, \delta_{\mathrm{dof}}\right)\right]^2},
\end{equation}
if $\min_{\mu_d \in \mathcal{M}_d} \mathrm{GCV}(\mu_d) \ge 0.999\,\mathrm{MSE}_0$, the solver abstains ($\bar{\mu}_d^* = \infty$, $\alpha_d^* = \mathbf{0}$); otherwise $\mu_d^* = \arg\min_{\mu_d \in \mathcal{M}_d} \mathrm{GCV}(\mu_d)$ defines $\bar{\mu}_d^* = \tau_S \mu_d^*$ and unique dual solution $\alpha^* = [(\alpha_d^*)^\top, (\alpha_a^*)^\top]^\top$:
\begin{equation}
\label{eq:dual_backsub}
\begin{aligned}
\alpha_d^* &= \frac{1}{\tau_S} W_d^{1/2}(\tilde{S} + \mu_d^* I_{n_d})^{-1}\tilde{r}_{\mathrm{eff}} \\
&= \left(S + \bar{\mu}_d^* W_d^{-1}\right)^{-1} r_{\mathrm{eff}}, \\
\alpha_a^* &= (K_{aa} + \mu_a I_{n_a})^{-1}\left(r_a - K_{ad}\alpha_d^*\right).
\end{aligned}
\end{equation}
\item \emph{Primal Masked Reconstruction and Zero Mask-Leakage:} Reconstructing each slot displacement at finite $\bar{\mu}_d^*$ as
\begin{equation}
\label{eq:primal_recon}
\Delta\Theta_\ell^* = [\Delta W_\ell^*, \Delta b_\ell^*]
= \frac{\gamma_\ell}{\bar{\kappa}}\, \hat{M}_\ell \odot \sum_{q=1}^n \alpha_q^* \tilde{\Phi}_{q,\ell}
\end{equation}
recovers the unique global minimizer of Eq.~\eqref{eq:primal_ridge} ($\Delta\Theta_\ell^* = \mathbf{0}$ when $\alpha_d^* = \mathbf{0}, r_a = \mathbf{0}$) and guarantees identically zero causal-mask leakage:
\begin{equation}
\label{eq:zero_mask_leak}
(1 - M_\ell) \odot \Delta W_\ell^* = \mathbf{0}, \quad \forall \ell \in \mathcal{S}.
\end{equation}
\end{enumerate}
\end{proposition}

\begin{IEEEproof}
For any finite $\bar{\mu}_d > 0$, Eq.~\eqref{eq:primal_ridge} is strictly convex since $\tilde{\gamma}_\ell > 0$. Setting the gradient with respect to $\Delta\theta_\ell$ to zero yields $\Delta\theta_\ell^* = \tilde{\gamma}_\ell \Phi_\ell^\top \alpha^*$ with $\alpha_d^* = \frac{1}{\bar{\mu}_d} W_d(r_d - \sum_{s \in \mathcal{S}} \Phi_{s,d}\Delta\theta_s^*)$ and $\alpha_a^* = \frac{1}{\mu_a}(r_a - \sum_{s \in \mathcal{S}} \Phi_{s,a}\Delta\theta_s^*)$. Substituting $\sum_{s \in \mathcal{S}} \Phi_s \Delta\theta_s^* = K\alpha^*$ produces the $2 \times 2$ block system $(K_{dd} + \bar{\mu}_d W_d^{-1})\alpha_d^* + K_{da}\alpha_a^* = r_d$ and $K_{ad}\alpha_d^* + (K_{aa} + \mu_a I_{n_a})\alpha_a^* = r_a$. Eliminating $\alpha_a^*$ (since $K_{aa} \succeq 0, \mu_a > 0$) yields $(S + \bar{\mu}_d W_d^{-1})\alpha_d^* = r_{\mathrm{eff}}$ in Eqs.~\eqref{eq:schur_complement} and \eqref{eq:dual_backsub}; when $\bar{\mu}_d \to \infty$ (abstention), $\alpha_d^* \to \mathbf{0}$. Unvectorizing $\Delta\theta_\ell^* = \tilde{\gamma}_\ell \Phi_\ell^\top \alpha^*$ via Eq.~\eqref{eq:masked_jacobian} gives Eq.~\eqref{eq:primal_recon}, and binary mask idempotence $(1 - M_\ell) \odot M_\ell = \mathbf{0}$ establishes Eq.~\eqref{eq:zero_mask_leak}.
\end{IEEEproof}

\textbf{Domain Primitives:} Beyond avoiding hidden-covariance rank collapse by imposing only $n_a$ scalar functional constraints in $\mathbb{R}^n$, Layer 2 provides two domain-specific closed-form primitives:
(i) \emph{sub-plan pseudo-anchor synthesis} (\texttt{synthesize\_subplan\_anchors}), which projects multi-table QD queries onto 1-table scans and 2-table sub-joins (scaling baseline log-predictions by $0.25 \cdot \delta_{\mathrm{tbl}}$ under table-count drift $\delta_{\mathrm{tbl}}$) and appends them solely to the Schur block $K_{aa}$ (excluded from ground-truth Gate 2 metrics); and
(ii) \emph{contrast-orthogonal DD catalog marginal calibration} (\texttt{apply\_catalog\_marginal\_calibration\_}), which aligns per-table DD categorical output logits with 1D catalog Bayes log-odds shifts $\delta_\ell$ via a closed-form rank-1 update $\Delta E = \delta_\ell a^\top$, $a = (h_{\mathrm{unk}} h_{\mathrm{unk}}^\top + \lambda_{\mathrm{con}} C_{\mathrm{con}} + \mu_{\mathrm{ridge}} I)^{-1} h_{\mathrm{unk}}$ on tied categorical output embeddings (or direct readout bias shift when unembedded) prior to 1--2 Schur-GCV join-alignment steps.

\subsection{Layer 3: Four-Gate Physical Safety Sandbox and Pareto Anchor-Budget Ray Calibration}
\label{sec:layer3}

\textbf{Four-Gate Physical Safety Sandbox:} Every candidate checkpoint $\Theta_{\mathrm{cand}}$ is verified against $\Theta_0$ on validation telemetry $(\mathcal{D}_{\mathrm{anc}}, \mathcal{D}_{\mathrm{fail}})$ before commit:

\emph{Gate 1 (Structural Finite Sanity and Causal-Mask Zero-Leakage):} Asserts finite parameters/buffers, $\dim(\Theta_{\mathrm{cand}}) = \dim(\Theta_0) = P$, and
\begin{equation}
\label{eq:gate1}
\max_{\ell \in \mathcal{L}_{\mathrm{mask}}}
\left\| (1 - M_\ell) \odot \left(W_{\ell,\mathrm{cand}} - W_{\ell,0}\right) \right\|_\infty
\le 10^{-7}.
\end{equation}

\emph{Gate 2 (Asymmetric Validation-Anchor Severity Guard):} Using prediction shift $d(q) = Q(\hat{c}_0(q), \hat{c}_{\mathrm{cand}}(q))$, baseline Q-error $Q_0(q) = Q(c(q), \hat{c}_0(q))$, and candidate Q-error $Q_{\mathrm{cand}}(q) = Q(c(q), \hat{c}_{\mathrm{cand}}(q))$ over ground-truth anchors $q \in \mathcal{D}_{\mathrm{anc}}$, Gate 2 evaluates validation regression metrics (distinct from holdout test superscripts $\mathrm{test}$ in Section~\ref{sec:exp_setup}):
\begin{equation}
\label{eq:gate2_metrics}
\begin{aligned}
\mathrm{QReg}_{\mathrm{anc}}^{\mathrm{val}}(\Theta_{\mathrm{cand}}) &=
\frac{100}{n_a} \sum_{q \in \mathcal{D}_{\mathrm{anc}}}
\mathbb{I}\!\Big[d(q) > 1.10 \\[-2pt]
&\quad \land Q_{\mathrm{cand}}(q) > \max(2.0, 1.05 Q_0(q))\Big], \\
\Delta\ell_{\mathrm{anc}}^{\mathrm{val}}(\Theta_{\mathrm{cand}}) &=
\frac{1}{n_a} \sum_{q \in \mathcal{D}_{\mathrm{anc}}}
\max\!\Big(0,\, \ln\frac{Q_{\mathrm{cand}}(q)}{Q_0(q)}\Big), \\
\mathrm{Sev}_{>10\times}^{\mathrm{val}}(\Theta_{\mathrm{cand}}) &=
\frac{100}{n_a} \sum_{q \in \mathcal{D}_{\mathrm{anc}}}
\mathbb{I}\!\Big[d(q) > 1.50 \\[-2pt]
&\quad \land Q_{\mathrm{cand}}(q) > \max(10.0, 3.5 Q_0(q))\Big].
\end{aligned}
\end{equation}
Conditioned on buffer failure ratio $\eta_{\mathrm{shift}} = n_d / (n_d + n_a)$, Gate 2 enforces $\Delta\ell_{\mathrm{anc}}^{\mathrm{val}} \le 0.35$, $\mathrm{Sev}_{>10\times}^{\mathrm{val}} \le 3.5\%$ when $\eta_{\mathrm{shift}} < 0.20$ and $\Delta\ell_{\mathrm{anc}}^{\mathrm{val}} \le \min(1.35, \max(0.42, 1.75\eta_{\mathrm{shift}}))$, $\mathrm{Sev}_{>10\times}^{\mathrm{val}} \le \min(20.0\%, \max(6.0\%, 26.0\%\cdot\eta_{\mathrm{shift}}))$ when $\eta_{\mathrm{shift}} \ge 0.20$ (plus at least a $1\%$ relative joint log-Q reduction over $\mathcal{D}_{\mathrm{anc}} \cup \mathcal{D}_{\mathrm{fail}}[:\!120]$ whenever $\Delta\ell_{\mathrm{anc}}^{\mathrm{val}} > 0.25$). Because failure buffers with $n_d / (n_d + n_a) \ge 0.20$ activate the permissive branch even on static snapshots, final anchor-regression control relies primarily on explicit $\tau_{\mathrm{qreg}}$ ray calibration below.

\emph{Gate 3 (Counterfactual SQL Superset Monotonicity on QD Models):} Asserts $\hat{c}_{\mathrm{cand}}(Q) \ge 1$ everywhere and, on featurized QD adapters supporting single-predicate relaxation ($Q_{\mathrm{sup}} \supseteq Q$ over $\mathcal{D}_{\mathrm{fail}}[:\!60]$), enforces
\begin{equation}
\label{eq:gate3}
(1 + \tilde{\epsilon}_{\mathrm{mono}})\,\hat{c}_{\mathrm{cand}}(Q_{\mathrm{sup}}) \ge \hat{c}_{\mathrm{cand}}(Q), \quad \tilde{\epsilon}_{\mathrm{mono}} = 0.05,
\end{equation}
rejecting candidates whose violation rate exceeds $\max(0.24,\, r_{\mathrm{viol}}(\Theta_0) + 0.12)$.

\emph{Gate 4 (1--2 Table Sub-Plan Rank Stability on QD Models):} Extracts up to $36$ constituent 1-table scans and 2-table sub-joins $\mathcal{P}_{\mathrm{sub}}$ from $\mathcal{D}_{\mathrm{anc}}[:\!24] \cup \mathcal{D}_{\mathrm{fail}}[:\!24]$ on QD models. Whenever $|\mathcal{P}_{\mathrm{sub}}| \ge 6$ and at least $10$ well-separated pairs $\mathcal{E}_{\mathrm{sep}} = \{(Q_i, Q_j) : i < j \land |\ln \hat{c}_0(Q_i) - \ln \hat{c}_0(Q_j)| \ge \ln 5.0\}$ exist, Gate 4 bounds pairwise rank inversions:
\begin{equation}
\label{eq:gate4}
\begin{aligned}
r_{\mathrm{inv}}(\Theta_{\mathrm{cand}}) &=
\frac{1}{|\mathcal{E}_{\mathrm{sep}}|} \sum_{(Q_i, Q_j) \in \mathcal{E}_{\mathrm{sep}}}
\mathbb{I}\!\Big[\big(\ln \hat{c}_0(Q_i) - \ln \hat{c}_0(Q_j)\big) \\
&\qquad \cdot \big(\ln \hat{c}_{\mathrm{cand}}(Q_i) - \ln \hat{c}_{\mathrm{cand}}(Q_j)\big) < 0\Big]
\le \tau_{\mathrm{inv}},
\end{aligned}
\end{equation}
with $\tau_{\mathrm{inv}} \in \{0.05, 0.09\}$, limiting erratic bottom-up Selinger DP sub-plan flips~\cite{selinger1979access}. (On factorized DD star-join records, query-featurizer hooks for Gates 3--4 are bypassed and Gates 1--2 govern acceptance.)

\textbf{Closed-Form Pareto Anchor-Budget Ray Calibration:} Across gate-passing proposals, the session retains $\Theta_{\mathrm{best}} = \Theta_0 + \Delta\Theta$ minimizing validation calibration risk $\mathcal{R}_{\mathrm{cal}}$ strictly on $(\mathcal{D}_{\mathrm{fail}}, \mathcal{D}_{\mathrm{anc}})$. Defining subset log-quantile risk $\mathcal{R}_{\mathrm{dist}}(\mathcal{Q}) = 0.30\ln Q_{0.95} + 0.14\ln Q_{0.99} + 0.10\ln Q_{\max} + 0.15\ln Q_{0.75} + 0.11\ln Q_{0.50} + 0.20\sqrt{\mathrm{LogMSE}(\mathcal{Q})}$, the exact session objective is
\begin{equation}
\label{eq:val_cal_risk}
\begin{aligned}
\mathcal{R}_{\mathrm{cal}}(\Theta) &= 0.75\,\mathcal{R}_{\mathrm{dist}}(\mathcal{D}_{\mathrm{fail}}) + 0.25\,\mathcal{R}_{\mathrm{dist}}(\mathcal{D}_{\mathrm{fail}}\!\cup\!\mathcal{D}_{\mathrm{anc}}) \\
&\quad + w_{\mathrm{anc}}\,\Delta\ell_{\mathrm{anc}}^{\mathrm{val}} + 0.025\,\mathrm{Sev}_{>10\times}^{\mathrm{val}},
\end{aligned}
\end{equation}
with $w_{\mathrm{anc}} = \max(0.45,\, 1.25(1-\eta_{\mathrm{shift}}))$, augmented by a tail non-degradation barrier if overall pool $\mathrm{CVaR}_{0.90}$ or $\mathrm{LogMSE}$ worsens beyond tolerance. At finalization (\texttt{finalize\_pareto\_calibration}), $\Theta_{\mathrm{best}}$ is projected onto tolerable validation-anchor budget $\tau_{\mathrm{qreg}}$ along the weight ray $\Theta(\beta) = \Theta_0 + \beta \Delta\Theta$ ($\beta \in [0, 1]$) on $\mathcal{D}_{\mathrm{anc}}$ with zero holdout access and zero SGD:
\begin{equation}
\label{eq:ray_calibration}
\beta^* = \max\Big\{\beta \in [0, 1] \;:\; \mathrm{QReg}_{\mathrm{anc}}^{\mathrm{val}}(\Theta(\beta)) \le \tau_{\mathrm{qreg}}\Big\}.
\end{equation}
Gate 1 holds identically along the linear ray ($\beta(1 - M_\ell)\odot \Delta W_\ell = \mathbf{0}$). If $\beta = 1$ already satisfies Eq.~\eqref{eq:ray_calibration}, $\beta^* = 1$ is returned in $1$ evaluation; otherwise, a $21$-point uniform grid scan over $[0, 1]$ locates the largest budget-feasible bracket followed by $8$ bisection steps resolving $\beta^*$ to $< 2 \times 10^{-4}$ precision in at most $30$ anchor-only forward passes.

\emph{Pareto Knee Selection and Split-Anchor Out-of-Span Calibration:} Selecting $\tau_{\mathrm{qreg}} = 35\%$ accommodates benign $2\times$ anchor boundary fluctuations that rarely alter DP join ordering while damping excessive nonlinear weight steps prior to Selinger DP phase transitions. We note an inherent finite-sample statistical nuance: when the full validation anchor buffer $\mathcal{D}_{\mathrm{anc}}$ is shared between forming $K_{aa}$ in Eq.~\eqref{eq:schur_complement} (which suppresses first-order drift along $\mathrm{rowspan}(\Phi_a)$) and evaluating Eq.~\eqref{eq:ray_calibration}, in-span validation residuals underestimate first-order variance along orthogonal directions $\mathrm{rowspan}(\Phi_a)^\perp$ when $P \gg n_a$. Whenever stricter out-of-sample anchor preservation is required on high-dimensional skewed schemas, either tightening $\tau_{\mathrm{qreg}} \in [5\%, 20\%]$ or partitioning $\mathcal{D}_{\mathrm{anc}} = \mathcal{D}_{\mathrm{anc}}^{\mathrm{fit}} \sqcup \mathcal{D}_{\mathrm{anc}}^{\mathrm{cal}}$ (\emph{Split-Anchor}, e.g., $80\%$ entering $K_{aa}$ and a disjoint $20\%$ held out of $\mathrm{rowspan}(\Phi_a)$ solely for Eq.~\eqref{eq:ray_calibration}) eliminates in-span optimism (quantified empirically on \texttt{IMDB} in Section~\ref{sec:exp_static}).

\subsection{Layer 4: Closed-Loop Refinement, Zero-API Replay, and Complexity Analysis}
\label{sec:layer4}

Algorithm~\ref{alg:surgery} details the complete multi-step re-linearized surgery procedure ($T_{\max} \le 9$ turns in cold-start LLM discovery mode, or $1$ cached script execution in zero-API replay mode).

\begin{algorithm}[t]
\caption{In-Place Weight-Space Surgery Framework}
\label{alg:surgery}
\begin{algorithmic}[1]
\REQUIRE Deployed model $\Theta_0 \in \mathbb{R}^P$, failures $\mathcal{D}_{\mathrm{fail}}$ ($n_d$), anchors $\mathcal{D}_{\mathrm{anc}}$ ($n_a$), budget $\tau_{\mathrm{qreg}} = 35\%$
\ENSURE Calibrated in-place parameters $\Theta' \in \mathbb{R}^P$ ($\dim(\Theta') = P$)
\STATE $(\mathcal{L}, \mathrm{IR}) \leftarrow \text{AutoGraphIntrospect}(\Theta_0, \mathcal{Q}_{\mathrm{probe}})$
\STATE $\Theta_{\mathrm{cur}} \leftarrow \Theta_0$;\; $\Theta_{\mathrm{best}} \leftarrow \Theta_0$;\; $r_{\mathrm{best}} \leftarrow \mathcal{R}_{\mathrm{cal}}(\Theta_0;\, \mathcal{D}_{\mathrm{fail}}, \mathcal{D}_{\mathrm{anc}})$
\STATE $z_a^{\mathrm{ref}} \leftarrow z_a(\Theta_0)$ \COMMENT{Pin baseline anchor predictions}
\FOR{each AST-verified proposal $t = 1, \dots, T_{\max}$ (live LLM or cached script)}
  \STATE Initialize clone $\Theta^{(0)} \in \{\Theta_0, \Theta_{\mathrm{cur}}\}$; select slots $\mathcal{S} \subseteq \mathcal{L}$ and steps $S_{\mathrm{GN}} \in [1, 3]$
  \STATE Optionally apply rank-1 DD catalog marginal calibration on $\Theta^{(0)}$ (under data drift)
  \FOR{re-linearization step $s = 1, \dots, S_{\mathrm{GN}}$}
    \STATE Trace $z(\Theta^{(s-1)})$ and masked Grams $\{K_\ell\}_{\ell \in \mathcal{S}}$ on $\mathcal{D}_{\mathrm{fail}} \cup \mathcal{D}_{\mathrm{anc}}$ via Prop.~\ref{prop:join_adjoint} and Eq.~\eqref{eq:masked_jacobian}
    \STATE Form $K$, Schur complement $S$, and pinned residuals $(r_d, r_a)$ via Eqs.~\eqref{eq:weighted_gram}--\eqref{eq:schur_complement}
    \STATE Select $\mu_d^*$ by GCV (or abstain if $\ge 0.999\,\mathrm{MSE}_0$) in Eq.~\eqref{eq:gcv_criterion}; compute $\alpha^*$ via Eq.~\eqref{eq:dual_backsub}
    \STATE $\Theta^{(s)} \leftarrow \Theta^{(s-1)} + \{\Delta\Theta_\ell^*\}_{\ell \in \mathcal{S}}$ via masked primal update Eq.~\eqref{eq:primal_recon}
  \ENDFOR
  \IF{$\mathcal{G}_{1:4}(\Theta^{(S_{\mathrm{GN}})}, \Theta_0;\, \mathcal{D}_{\mathrm{anc}}, \mathcal{D}_{\mathrm{fail}}) = \mathrm{pass}$}
    \STATE $\Theta_{\mathrm{cur}} \leftarrow \Theta^{(S_{\mathrm{GN}})}$
    \IF{$\mathcal{R}_{\mathrm{cal}}(\Theta^{(S_{\mathrm{GN}})};\, \mathcal{D}_{\mathrm{fail}}, \mathcal{D}_{\mathrm{anc}}) \le r_{\mathrm{best}}$}
      \STATE $\Theta_{\mathrm{best}} \leftarrow \Theta^{(S_{\mathrm{GN}})}$;\; $r_{\mathrm{best}} \leftarrow \mathcal{R}_{\mathrm{cal}}(\Theta^{(S_{\mathrm{GN}})};\, \mathcal{D}_{\mathrm{fail}}, \mathcal{D}_{\mathrm{anc}})$
    \ENDIF
  \ENDIF
\ENDFOR
\STATE $\Delta\Theta \leftarrow \Theta_{\mathrm{best}} - \Theta_0$;\; solve $\beta^* \in [0, 1]$ on $\mathcal{D}_{\mathrm{anc}}$ via grid-and-bisection in Eq.~\eqref{eq:ray_calibration}
\RETURN $\Theta' \leftarrow \Theta_0 + \beta^* \Delta\Theta$
\end{algorithmic}
\end{algorithm}

\textbf{Time and Space Complexity:} Local GPU/CPU compute latency $T_{\mathrm{comp}}$ (tracked separately from cold-start remote LLM synthesis latency $T_{\mathrm{API}}$, where $T_{\mathrm{API}} = 0$ under cached script replay) comprises three stages per inner step:
\begin{enumerate}
\item \emph{Introspection, Star-Join Contraction, and Stage-II VJP:} Graph introspection runs once in $O(C_{\mathrm{fwd}})$ time. On star-join DD graphs over $n = |\mathcal{Q}| \le 200$ queries with mean join arity $\bar{m}$, \texttt{\_TableProbCache} restricts Stage-I forwards to $U_t \le n$ unique evaluations on edited tables $\mathcal{T}_{\mathrm{edit}}$ ($U_t = 0$ on cached partner tables), while Stage-II chunked VJPs backpropagate across $M_t \le n$ queries referencing $t \in \mathcal{T}_{\mathrm{edit}}$, yielding
\begin{equation}
\label{eq:contraction_complexity}
T_{\mathrm{join}} = O\!\left(\sum_{t \in \mathcal{T}_{\mathrm{edit}}} \!\big(U_t C_{\mathrm{fwd},t} + M_t C_{\mathrm{bwd},t}\big) + n \bar{m}^2 D_k\right),
\end{equation}
with active GPU workspace bounded to $O(b_{\max}(m_0 m_1 + A_{\mathrm{act}}) + P)$ ($1.44\text{ GiB}$ on \texttt{IMDB}) plus configurable LRU probability cache memory.
\item \emph{Gram Assembly and $P$-Independent Dual Schur-GCV Matrix Solve:} Row-blocked \texttt{float64} Gram assembly over active slots $\mathcal{S}$ takes $O(n^2 \sum_{\ell \in \mathcal{S}} p_\ell)$ operations in \texttt{phi} mode (or $O(n^2 T^2 (d_{\mathrm{out},\ell} + d_{\mathrm{aug},\ell}))$ with $O(n^2 T^2)$ temporary chunk buffers in unmasked \texttt{tok} mode). Once $K \in \mathbb{R}^{n \times n}$ is assembled, forming $S$ and evaluating GCV across $|\mathcal{M}_d| = 9$ ridge candidates takes
\begin{equation}
\label{eq:dual_complexity}
T_{\mathrm{dual}} = O\!\left(n_a^3 + n_a^2 n_d + n_d^2 n_a + |\mathcal{M}_d|\, n_d^3\right) = O(n^3),
\end{equation}
which depends only on telemetry count $n \le 200$ ($< 5\text{ ms}$ on CPU, independent of $P$), followed by $O(n \sum_{\ell \in \mathcal{S}} p_\ell)$ primal reconstruction.
\item \emph{Safety Gates and Ray Calibration:} Gate 1 scans $O(P)$ parameters, Gates 2--4 evaluate $O(n_a + n_d + |\mathcal{P}_{\mathrm{sub}}|)$ forward queries, and ray calibration executes at most $30$ anchor-only forward passes ($1$ pass when $\beta^* = 1$). Overwriting $\Theta_0$ in place guarantees $1.00\times$ online query inference memory and latency.
\end{enumerate}


\section{Experimental Evaluation}
\label{sec:exp}

We evaluate the proposed in-place weight-space surgery framework across seven neural cardinality estimators spanning query-driven (QD) and star-join data-driven (DD) paradigms, twenty-three static and multi-ratio data-update snapshots on two real-world relational benchmarks, and physical SQL execution inside \texttt{DuckDB 2.0.1}~\cite{raasveldt2019duckdb}. Our evaluation addresses five core questions:
\begin{itemize}[leftmargin=1.15em]
    \item \textbf{Q1 (Static Long-Tail Calibration):} Can zero-SGD in-place surgery compress full holdout Q-error distributions ($0\%$ data drift) across seen and unseen architectures without inducing severe anchor regressions?
    \item \textbf{Q2 (Multi-Ratio Data Drift Adaptation):} Under pure insertions ($+10\%$ to $+100\%$), correlated deletions ($-10\%$ to $-70\%$), mixed updates ($20\%$ to $80\%$ data modification ratios), and non-star cyclic/multi-key joins, how does our framework compare against continual fine-tuning, native refreshes, NLP model editing, and full retraining?
    \item \textbf{Q3 (Pareto Anchor-Budget Trade-Off \& Physical SQL Latency):} How does validation anchor budget $\tau_{\mathrm{qreg}}$ govern the Pareto frontier between tail Q-error and anchor stability, and does $\tau_{\mathrm{qreg}}=35\%$ eliminate Selinger DP join-order phase cliffs in \texttt{DuckDB 2.0.1}?
    \item \textbf{Q4 (Decomposed Update Efficiency, Zero-API Replay, \& VRAM Scaling):} What are the warm local compute time $T_{\mathrm{comp}}$, cold-start wall-clock time $T_{\mathrm{wall}} = T_{\mathrm{comp}} + T_{\mathrm{API}}$, zero-API cached program replay accuracy, and peak VRAM footprint relative to iterative baselines and decomposed full retraining?
    \item \textbf{Q5 (Multi-Seed Stability \& Controlled Component Ablations):} Across matched random telemetry seeds on all five QD architectures, what are the isolated contributions of multi-layer Schur-GCV solving, safety-gated Pareto calibration, and LLM white-box spectral parameterization?
\end{itemize}

\subsection{Experimental Setup}
\label{sec:exp_setup}

\textbf{Benchmarks, Schemas, and Quarantine Protocol:} We evaluate on two multi-table relational benchmarks exhibiting skewed attribute distributions and high-order join correlations:
\begin{enumerate}[leftmargin=1.35em,label=\arabic*)]
    \item \textbf{\texttt{STATS} (\texttt{STATS-CEB}~\cite{han2021cardinality}):} An 8-table real-world StackExchange database containing $1{,}003{,}602$ tuples across \texttt{users}, \texttt{posts}, \texttt{comments}, \texttt{votes}, \texttt{badges}, \texttt{postLinks}, \texttt{postHistory}, and \texttt{tags}. QD estimators are evaluated on the primary holdout workload \texttt{STATS-All} ($350$ unseen multi-table join queries) and a dedicated non-star \texttt{STATS-Cyclic/MultiKey} holdout workload ($179$ unseen cyclic and composite-key join queries). Star-join autoregressive DD models are evaluated on \texttt{STATS-postid} ($300$ unseen star-join queries over the \texttt{post\_id} join domain).
    \item \textbf{\texttt{IMDB} (\texttt{JOB-light-ranges} \& \texttt{JOB-light}~\cite{leis2015good,kipf2019mscn}):} A 6-table real-world Internet Movie Database (\texttt{title}, \texttt{cast\_info}, \texttt{movie\_info}, \texttt{movie\_info\_idx}, \texttt{movie\_companies}, \texttt{movie\_keyword}) totaling $36.2\text{M}$ rows over a global hub join-key dictionary of $D_k = 2{,}529{,}038 = 457 \times 5{,}534$ distinct \texttt{movie\_id} keys. Holdout accuracy is evaluated on \texttt{JOB-light-ranges} ($800$ unseen multi-predicate range-join queries) as well as \texttt{JOB-light} ($70$ unseen benchmark queries).
\end{enumerate}
To enforce strict holdout quarantine, operational maintenance telemetry $(\mathcal{D}_{\mathrm{fail}}, \mathcal{D}_{\mathrm{anc}})$ is drawn exclusively from a disjoint validation pool satisfying $(\mathcal{D}_{\mathrm{fail}} \cup \mathcal{D}_{\mathrm{anc}}) \cap \mathcal{D}_{\mathrm{test}} = \emptyset$ ($290$ validation queries on \texttt{STATS} QD yielding $n_a \le 280, n_d \le 130$; $300$ validation queries on \texttt{IMDB} QD yielding $n_a \le 280, n_d \le 160$; and $100$ / $200$ star-join validation queries on \texttt{STATS} / \texttt{IMDB} DD yielding $n_a \le 120, n_d \le 80$, with $Q_0 \le 2.0$ for $\mathcal{D}_{\mathrm{anc}}$). Every online updater (\textbf{Ours}, \texttt{ExpReplay}, \texttt{EWC}, \texttt{AlphaEdit}, \texttt{DDUp}, and \texttt{LIMAO}) consumes the \emph{exact same} $(\mathcal{D}_{\mathrm{fail}}, \mathcal{D}_{\mathrm{anc}})$ buffers, and zero diagnostic probes, Schur-GCV solves, Gates 1--4, or $\tau_{\mathrm{qreg}}$ ray calibrations ever access $\mathcal{D}_{\mathrm{test}}$.

\textbf{Static, Single-Hop, and Sequential Multi-Hop Drift Protocols:} Beyond the unmodified full snapshot (\texttt{Static\_0\%\_Drift}), foreign-key-consistent snapshots are constructed via chronological/attribute-windowed slicing over the global schema dictionary across three drift regimes:
(i) \emph{pure insertion} at $+10\%$, $+25\%$, $+50\%$, and $+100\%$ data update ratios (starting from a $50\%$ chronological base checkpoint for QD models, and from the standard $80\%$ chronological checkpoint up to $+25\%$ full-database insertion for \texttt{IMDB} DD models);
(ii) \emph{pure deletion} at $-10\%$, $-25\%$, $-50\%$, and $-70\%$ on \texttt{STATS} ($-10\%$, $-25\%$, $-50\%$ on \texttt{IMDB}; $-70\%$ is excluded on \texttt{STATS} DD where star-join support becomes sparse); and
(iii) \emph{mixed update} combining simultaneous deletions and insertions at $20\%$ ($-10\%/+10\%$), $50\%$ ($-25\%/+25\%$), and $80\%$ ($-40\%/+40\%$) data modification ratios ($20\%$ and $50\%$ on \texttt{IMDB} DD). Across both datasets, this yields $23$ database snapshots and $153$ controlled single-hop maintenance tasks ($82$ on \texttt{STATS}: $12 \times 5$ QD $+$ $11 \times 2$ DD; $71$ on \texttt{IMDB}: $11 \times 5$ QD $+$ $8 \times 2$ DD), each adapting from its regime's pre-drift checkpoint $\Theta_0$ to isolate per-ratio sensitivity. In addition, we evaluate \emph{sequential 5-hop continual drift} ($\Theta_0 \to \Theta_1 \to \dots \to \Theta_5$ chained in-place without resetting to $\Theta_0$) across all five QD architectures on both benchmarks (Section~\ref{sec:exp_drift}).

\textbf{Evaluated Cardinality Estimators (7 Architectures):} We evaluate five QD and two star-join DD architectures:
(1) \texttt{MSCN}~\cite{kipf2019mscn} (multi-set convolutional pooling network);
(2) \texttt{LW-NN}~\cite{dutt2019selectivity} (lightweight neural range estimator);
(3) \texttt{QueryFormer}~\cite{zhao2022queryformer} (plan-tree self-attention Transformer);
(4) \texttt{ALECE}~\cite{li2023alece} (dynamic-histogram cross-attention hybrid);
(5) \texttt{GNN-CardEst} (an edge-aware gated message-passing graph neural network wrapped solely via \texttt{UniversalGraphAdapter} as a \emph{zero-shot unseen architecture});
(6) \texttt{DistJoin-MADE}~\cite{germain2015made,yang2020neurocard,wu2023factorjoin} (per-table conditional MADE networks with 2D ANPM join-key factorization); and
(7) \texttt{DistJoin-Transformer}~\cite{yang2020neurocard,wu2023factorjoin} (per-table causal Transformer density models over 1D radix-factorized join keys).

\textbf{Compared Maintenance Baselines (12 Configurations):} We compare our Pareto-calibrated framework ($\tau_{\mathrm{qreg}} = 35\%$, $\mu_a = 4\times 10^{-4}$, temperature-$0$ \texttt{deepseek-chat}~\cite{deepseek2024v3} synthesis, plus zero-API cached program replay) against twelve baseline configurations:
\begin{itemize}[leftmargin=1.15em]
    \item \emph{Unmodified \& Catalog Baselines (3):} \texttt{Clean\_Baseline} ($0\%$ drift), \texttt{Stale\_Unchanged} (frozen pre-drift checkpoint), and \texttt{RowCount\_Refresh\_Only} (refreshing catalog $|T_t|$ in Eq.~\eqref{eq:dd_join_card} without weight edits).
    \item \emph{Architecture-Native Refreshes (3):} \texttt{ALECE\_HistRefresh}~\cite{li2023alece} (recomputing dynamic per-column histograms), \texttt{LWNN\_SketchRefresh}~\cite{dutt2019selectivity}, and \texttt{TupleStream\_IncNLL} (incremental tuple-stream NLL updates on DD models).
    \item \emph{SGD Continual Learning \& Drift SOTA (4):} \texttt{ExpReplay\_Adam}, \texttt{EWC\_Adam}~\cite{kirkpatrick2017ewc}, \texttt{DDUp}~\cite{kurmanji2023ddup} (SIGMOD'23 drift-distillation updater), and \texttt{LIMAO}~\cite{zhang2025limao} (PVLDB'25 lifelong modular query-driven updater). On per-table factorized DD estimators (where \texttt{DDUp}/\texttt{LIMAO} cannot differentiate through the $2.53\times 10^6$-key contraction without OOM), validation join queries are projected onto participating per-table filter sub-queries ($n_{a,t}\le 24$ anchors from $Q_0\le 1.8$ joins; $n_{d,t}\le 18$ exact-count failures from $Q_0\ge 3.2$ joins) to update each table network $f_{\Theta_t}$ prior to Eq.~\eqref{eq:dd_join_card} contraction.
    \item \emph{Closed-Form NLP Model Editing (1):} \texttt{AlphaEdit}~\cite{fang2025alphaedit} (ICLR'25 layer-local input-covariance null-space projection).
    \item \emph{Full Retraining Reference (1):} \texttt{Full\_Retrain\_Ref}, which collects exact ground-truth labels/tuples on the mutated snapshot and retrains the full estimator from scratch.
\end{itemize}

\textbf{Clean-Room Execution and DuckDB 2.0.1 Optimizer Protocol:} All experiments execute on a dedicated Linux server (dual Intel Xeon CPUs, 251 GiB RAM, isolated NVIDIA RTX 4090 48 GiB GPU). A hardware \texttt{LoadMonitor} enforces zero foreign GPU processes and low host CPU load ($100\%$ of timed and E2E rows satisfy \texttt{load\_ok=True}), clears all probability and Jacobian caches before every timed repeat ($3$ cold-start repeats median for jobs $<20\text{s}$), and disables inner-loop CUDA barriers. For physical SQL latency, queries run in in-memory \texttt{DuckDB 2.0.1}~\cite{raasveldt2019duckdb} (\texttt{SET threads = 1} on \texttt{STATS}, \texttt{SET threads = 4} on 36.2M-row \texttt{IMDB}) with \texttt{SET disabled\_optimizers = 'join\_order,build\_side\_probe\_side'} so \texttt{DuckDB} executes the exact physical join tree and hash-table build/probe orientation emitted by an external deterministic Selinger DP planner~\cite{selinger1979access}. For each connected bipartition $(S_1, S_2)$, the planner places the smaller estimated child $\hat{c}_{\mathrm{build}} = \min(\hat{c}(S_1), \hat{c}(S_2))$ on the hash-build (\texttt{RIGHT}) side and $\hat{c}_{\mathrm{probe}} = \max(\hat{c}(S_1), \hat{c}(S_2))$ on the probe (\texttt{LEFT}) side, minimizing $C(S_1 \cup S_2) = C(S_1) + C(S_2) + w_b \hat{c}_{\mathrm{build}} + w_p \hat{c}_{\mathrm{probe}} + w_o \hat{c}(S_1 \cup S_2)$ ($(w_b, w_p, w_o) = (0.25, 0, 1.0)$ on \texttt{STATS}; $(1.2, 1.0, 0.1)$ on \texttt{IMDB}), measured via $1$ warm-up plus $5$ timed executions per unique plan (median reported). A query is classified as a physical plan regression (\textbf{Regs}) iff $(t_{\mathrm{new}} - t_{\mathrm{base}} > \Delta_{\mathrm{abs}}) \land (t_{\mathrm{new}}/\max(t_{\mathrm{base}}, t_{\mathrm{floor}}) > r_{\mathrm{rel}})$ with $(\Delta_{\mathrm{abs}}, r_{\mathrm{rel}}, t_{\mathrm{floor}}) = (2.0\text{ms}, 1.20, 0.1\text{ms})$ on \texttt{STATS} and $(15.0\text{ms}, 1.15, 1.0\text{ms})$ on \texttt{IMDB} (symmetrically for improvements \textbf{Imps}). Holdout accuracy is evaluated on $\mathcal{D}_{\mathrm{test}}$ via $\mathrm{Mean}$, $\mathrm{GeoMean}$, and quantiles $[P_5, P_{25}, P_{50}, P_{75}, P_{95}, P_{99}]$, while holdout anchor stability is measured on disjoint holdout anchors ($Q_{\mathrm{orig}} \le 2.0$) via $\mathrm{QReg}_{\mathrm{anc}}^{\mathrm{test}}$ and severe physical degradation $\mathrm{Sev}_{>10\times}^{\mathrm{test}}$ ($Q_{\mathrm{new}} > 10 \land Q_{\mathrm{new}} > 2 Q_{\mathrm{orig}}$).

\begin{figure*}[!t]
\centering
\includegraphics[width=0.94\textwidth]{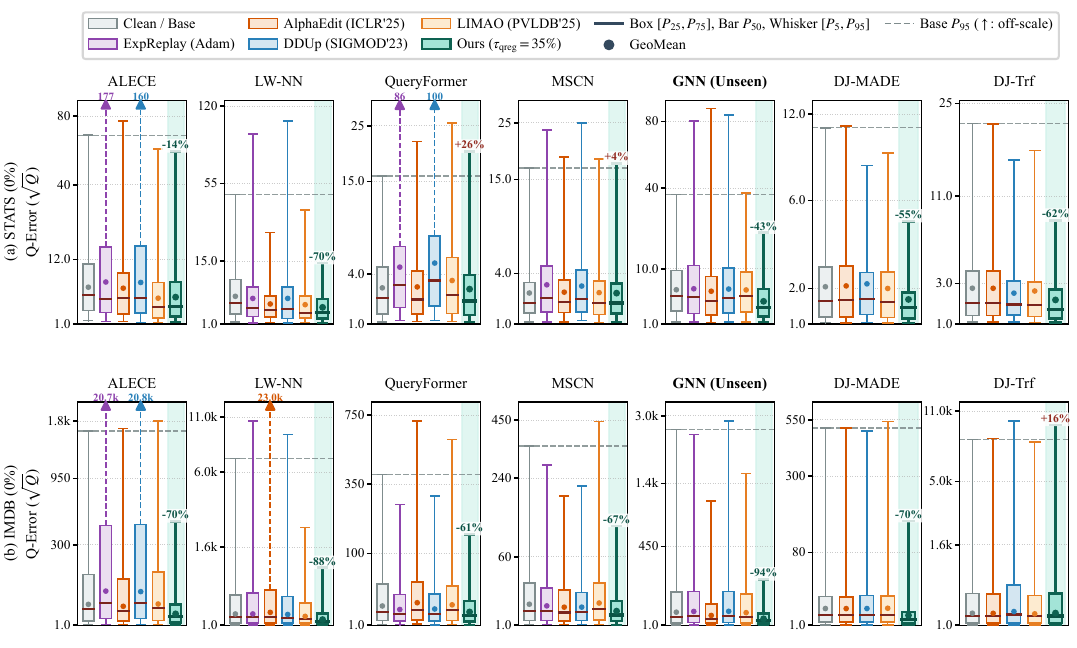}
\caption{Static holdout Q-error distributions (\texttt{0\%} drift, $\sqrt{Q}$ scale, independent per-model y-axes; $\uparrow$: off-scale $P_{95}$; $\pm X\%$: \textbf{Ours} $P_{95}$ change vs.\ \texttt{Clean}) across all 7 models on (a) \texttt{STATS} and (b) 36.2M-row \texttt{IMDB}.}
\label{fig:static_box}
\end{figure*}

\begin{table*}[!t]
\centering
\caption{Static Holdout Q-Error Calibration (\texttt{0\%} Drift) Across All 7 Estimators on \texttt{STATS} and 36.2M-Row \texttt{IMDB} (Lower is Better).}
\label{tab:static}
\setlength{\tabcolsep}{3.7pt}
\renewcommand{\arraystretch}{0.96}
\scriptsize
\resizebox{\textwidth}{!}{%
\begin{tabular}{ll rrrrr rrrrr}
\toprule
\multirow{2}{*}{\textbf{Estimator Architecture}} & \multirow{2}{*}{\textbf{Maintenance Method}} & \multicolumn{5}{c}{\textbf{\texttt{STATS} (\texttt{0\%} Drift, Unseen Holdout)}} & \multicolumn{5}{c}{\textbf{\texttt{IMDB} 36.2M (\texttt{0\%} Drift, Unseen-800)}} \\
\cmidrule(lr){3-7} \cmidrule(lr){8-12}
 & & Mean & $P_{50}$ & $P_{95}$ & $P_{99}$ & $\mathrm{Sev}_{>10\times}^{\mathrm{test}}$ & Mean & $P_{50}$ & $P_{95}$ & $P_{99}$ & $\mathrm{Sev}_{>10\times}^{\mathrm{test}}$ \\
\midrule
\multirow{7}{*}{\texttt{ALECE} (PVLDB'23)}
 & \texttt{Clean\_Baseline} & \textbf{27.0} & 4.43 & 67.52 & \textbf{770.56} & \textbf{0.00\%} & 1040.8 & 18.79 & 1631.56 & 28712.97 & \textbf{0.00\%} \\
 & \texttt{ExpReplay\_Adam} & 190.5 & 3.75 & 176.62 & 5060.78 & 34.21\% & $1.20\times 10^5$ & 31.39 & 20652.63 & $3.31\times 10^6$ & 24.30\% \\
 & \texttt{EWC\_Adam} & 158.7 & 3.75 & 119.43 & 3499.68 & 36.84\% & 1531.1 & 11.51 & 2896.27 & 47953.30 & 31.78\% \\
 & \texttt{AlphaEdit} (ICLR'25) & 5287.3 & 3.99 & 76.63 & 53303.64 & 1.32\% & 1212.7 & 14.88 & 1676.07 & 13545.98 & 33.64\% \\
 & \texttt{DDUp} (SIGMOD'23) & 171.9 & 4.01 & 159.92 & 4621.84 & 30.26\% & $1.30\times 10^5$ & 31.37 & 20765.53 & $3.35\times 10^6$ & 24.30\% \\
 & \texttt{LIMAO} (PVLDB'25) & 42.7 & \textbf{2.71} & 59.22 & 1232.10 & \textbf{0.00\%} & 950.5 & 20.48 & 1803.56 & 29917.79 & \textbf{0.00\%} \\
 & \textbf{Ours ($\tau_{\mathrm{qreg}}=35\%$)} & 34.7 & 2.77 & \textbf{57.76} & 1283.21 & \textbf{0.00\%} & \textbf{223.9} & \textbf{7.49} & \textbf{488.45} & \textbf{3561.28} & 14.95\% \\
\midrule
\multirow{7}{*}{\texttt{LW-NN} (PVLDB'19)}
 & \texttt{Clean\_Baseline} & \textbf{27.4} & 3.75 & 47.82 & 641.61 & \textbf{0.00\%} & 2690.9 & 27.66 & 7108.37 & 62454.29 & \textbf{0.00\%} \\
 & \texttt{ExpReplay\_Adam} & 52.4 & 2.95 & 93.63 & 798.57 & 11.25\% & 9151.1 & 26.63 & 10623.61 & 159479.61 & 11.49\% \\
 & \texttt{EWC\_Adam} & 46.8 & 2.91 & 45.50 & 798.11 & 28.75\% & 4933.9 & 15.99 & 6046.14 & 138186.52 & 35.63\% \\
 & \texttt{AlphaEdit} (ICLR'25) & 41.7 & 2.67 & 26.83 & \textbf{451.09} & 2.50\% & $6.76\times 10^5$ & 26.96 & 22990.60 & 534160.15 & 48.28\% \\
 & \texttt{DDUp} (SIGMOD'23) & 67.9 & 2.86 & 105.83 & 1375.13 & 13.75\% & 6407.5 & 23.53 & 9251.22 & 101145.31 & 9.20\% \\
 & \texttt{LIMAO} (PVLDB'25) & 35.7 & 2.34 & 38.11 & 1043.47 & 6.25\% & \textbf{1013.0} & 17.71 & 2496.71 & 19992.39 & 12.64\% \\
 & \textbf{Ours ($\tau_{\mathrm{qreg}}=35\%$)} & 60.7 & \textbf{2.27} & \textbf{14.24} & 589.38 & 1.25\% & 1476.8 & \textbf{9.22} & \textbf{882.12} & \textbf{13626.14} & 49.43\% \\
\midrule
\multirow{7}{*}{\texttt{QueryFormer} (PVLDB'22)}
 & \texttt{Clean\_Baseline} & 20.6 & 2.32 & \textbf{15.89} & \textbf{277.60} & \textbf{0.00\%} & 305.3 & 7.17 & 397.40 & 3787.51 & \textbf{0.00\%} \\
 & \texttt{ExpReplay\_Adam} & 86.3 & 3.17 & 86.48 & 867.93 & 3.40\% & 86.3 & 5.99 & 260.65 & 2215.97 & 26.24\% \\
 & \texttt{EWC\_Adam} & 54.1 & 2.95 & 51.42 & 406.71 & 1.36\% & 265.2 & 8.70 & 551.43 & 3335.54 & 37.59\% \\
 & \texttt{AlphaEdit} (ICLR'25) & 34.3 & 2.22 & 21.91 & 447.13 & 0.68\% & 20640.9 & 8.75 & 708.58 & 27204.06 & 27.66\% \\
 & \texttt{DDUp} (SIGMOD'23) & 102.7 & 3.51 & 100.09 & 980.73 & 4.76\% & 100.5 & 6.09 & 296.62 & \textbf{1705.24} & 29.08\% \\
 & \texttt{LIMAO} (PVLDB'25) & 29.6 & 2.46 & 22.94 & 605.46 & 0.68\% & 371.5 & 8.48 & 571.57 & 6185.10 & 2.84\% \\
 & \textbf{Ours ($\tau_{\mathrm{qreg}}=35\%$)} & \textbf{18.0} & \textbf{2.13} & 20.07 & 290.38 & \textbf{0.00\%} & \textbf{76.3} & \textbf{5.05} & \textbf{154.72} & 1762.04 & 21.28\% \\
\midrule
\multirow{7}{*}{\texttt{MSCN} (CIDR'19)}
 & \texttt{Clean\_Baseline} & \textbf{6.7} & 2.02 & \textbf{16.83} & \textbf{128.14} & \textbf{0.00\%} & 149.2 & 5.91 & 348.90 & 3068.78 & \textbf{0.00\%} \\
 & \texttt{ExpReplay\_Adam} & 9.9 & 2.31 & 23.59 & 144.22 & 1.15\% & 65.8 & 5.70 & 281.98 & 1011.04 & 21.28\% \\
 & \texttt{EWC\_Adam} & 9.2 & 2.89 & 25.52 & 142.46 & 0.57\% & 96.7 & 7.13 & 391.38 & 1169.86 & 19.15\% \\
 & \texttt{AlphaEdit} (ICLR'25) & 7.3 & 2.03 & 18.67 & 145.35 & \textbf{0.00\%} & 64.8 & 5.12 & 188.45 & 865.16 & 17.55\% \\
 & \texttt{DDUp} (SIGMOD'23) & 10.8 & 2.24 & 24.91 & 169.09 & 1.15\% & 50.8 & 5.36 & 216.87 & 780.66 & 21.28\% \\
 & \texttt{LIMAO} (PVLDB'25) & 7.9 & 2.03 & 18.26 & 162.77 & \textbf{0.00\%} & 168.4 & 6.66 & 403.99 & 1857.24 & \textbf{0.00\%} \\
 & \textbf{Ours ($\tau_{\mathrm{qreg}}=35\%$)} & 6.8 & \textbf{2.01} & 17.53 & 134.41 & \textbf{0.00\%} & \textbf{33.3} & \textbf{4.01} & \textbf{116.67} & \textbf{650.19} & 4.26\% \\
\midrule
\multirow{7}{*}{\texttt{GNN-CardEst} (Unseen Arch)}
 & \texttt{Clean\_Baseline} & 74.7 & 4.33 & 36.84 & 1707.93 & \textbf{0.00\%} & 958.7 & 9.51 & 2625.84 & 21046.36 & \textbf{0.00\%} \\
 & \texttt{ExpReplay\_Adam} & 111.2 & 4.22 & 80.17 & 1786.08 & 19.48\% & 2048.7 & 11.81 & 2494.97 & 26219.94 & 9.15\% \\
 & \texttt{EWC\_Adam} & 83.4 & 2.96 & 50.59 & 1178.47 & 9.09\% & 1327.4 & 11.75 & 2267.35 & 35618.67 & 3.52\% \\
 & \texttt{AlphaEdit} (ICLR'25) & 1072.2 & 3.62 & 89.31 & 3199.15 & 16.88\% & 595.9 & 6.32 & 1080.88 & 9770.86 & 7.04\% \\
 & \texttt{DDUp} (SIGMOD'23) & 109.8 & 4.04 & 84.38 & 1627.41 & 18.18\% & 1986.3 & 11.90 & 2855.95 & 27564.21 & 9.86\% \\
 & \texttt{LIMAO} (PVLDB'25) & 58.3 & 3.10 & 38.30 & 1071.97 & 5.19\% & 2138.3 & 9.97 & 2434.86 & 76915.61 & 11.97\% \\
 & \textbf{Ours ($\tau_{\mathrm{qreg}}=35\%$)} & \textbf{29.4} & \textbf{2.68} & \textbf{20.93} & \textbf{626.53} & \textbf{0.00\%} & \textbf{45.4} & \textbf{4.84} & \textbf{163.64} & \textbf{846.38} & 21.83\% \\
\midrule
\multirow{5}{*}{\texttt{DistJoin-MADE} (DD Star)}
 & \texttt{Clean\_Baseline} & 3.5 & 1.60 & 10.92 & 26.45 & \textbf{0.00\%} & 2604.4 & 4.61 & 510.23 & 11508.18 & \textbf{0.00\%} \\
 & \texttt{AlphaEdit} (ICLR'25) & 3.6 & 1.63 & 11.04 & 30.93 & \textbf{0.00\%} & 2513.4 & 4.62 & 510.18 & 11511.63 & \textbf{0.00\%} \\
 & \texttt{DDUp} (SIGMOD'23) & 129.2 & 1.66 & 8.17 & 32.31 & 1.09\% & 2666.9 & 4.54 & 495.77 & 11511.63 & \textbf{0.00\%} \\
 & \texttt{LIMAO} (PVLDB'25) & 3.7 & 1.64 & 11.92 & 35.60 & \textbf{0.00\%} & 2890.8 & 4.70 & 507.83 & 12574.69 & \textbf{0.00\%} \\
 & \textbf{Ours ($\tau_{\mathrm{qreg}}=35\%$)} & \textbf{2.2} & \textbf{1.42} & \textbf{5.04} & \textbf{11.18} & \textbf{0.00\%} & \textbf{395.1} & \textbf{2.59} & \textbf{153.39} & \textbf{8313.10} & 3.32\% \\
\midrule
\multirow{5}{*}{\texttt{DistJoin-Trf} (DD Star)}
 & \texttt{Clean\_Baseline} & 18.1 & 1.91 & 21.48 & 156.88 & \textbf{0.00\%} & 13274.4 & 28.99 & 8285.22 & \textbf{167082.39} & \textbf{0.00\%} \\
 & \texttt{AlphaEdit} (ICLR'25) & 17.7 & 1.91 & 21.41 & 154.60 & \textbf{0.00\%} & 13201.0 & 29.00 & 8373.13 & 170021.63 & \textbf{0.00\%} \\
 & \texttt{DDUp} (SIGMOD'23) & 4.4 & 1.82 & 15.76 & 49.79 & 0.65\% & 15123.7 & 38.88 & 10037.40 & 203101.18 & 1.08\% \\
 & \texttt{LIMAO} (PVLDB'25) & 25.1 & 1.79 & 16.55 & 208.63 & \textbf{0.00\%} & \textbf{12939.1} & \textbf{28.84} & \textbf{8170.66} & 182959.20 & \textbf{0.00\%} \\
 & \textbf{Ours ($\tau_{\mathrm{qreg}}=35\%$)} & \textbf{3.3} & \textbf{1.61} & \textbf{8.23} & \textbf{12.87} & \textbf{0.00\%} & 13551.5 & 29.97 & 9640.61 & 188232.58 & \textbf{0.00\%} \\
\bottomrule
\end{tabular}%
}
\end{table*}

\subsection{Static Long-Tail Calibration (Q1)}
\label{sec:exp_static}

Fig.~\ref{fig:static_box} and Table~\ref{tab:static} present the full holdout Q-error distributions and anchor stability metrics on unmodified static snapshots (\texttt{Static\_0\%\_Drift}) across all seven architectures. Even at $0\%$ data drift, deployed checkpoints suffer pronounced upper-tail skew ($P_{95}$ up to $67.52$ on \texttt{STATS} and $8285.22$ on 36.2M-row \texttt{IMDB}).

\textbf{Full-Distribution Compression and Zero-Shot Architectural Generalization:} As visualized by the teal box-and-whisker columns in Fig.~\ref{fig:static_box}(a)--(b), in-place weight-space surgery compresses not only the $P_{95}$ upper whisker and $P_{99}$ tail, but also the interquartile spread $[P_{25}, P_{75}]$, median $P_{50}$, and geometric mean Q-error simultaneously. On 36.2M-row \texttt{IMDB}, our framework reduces geometric mean Q-error from $27.62 \to 11.09$ ($P_{75}: 127.5 \to 27.9$, $P_{95}: 1631.6 \to 488.5$, $P_{99}: 28713.0 \to 3561.3$) on \texttt{ALECE}, from $44.54 \to 15.00$ ($P_{95}: 7108.4 \to 882.1$) on \texttt{LW-NN}, from $11.76 \to 7.18$ ($P_{95}: 397.4 \to 154.7$) on \texttt{QueryFormer}, and from $9.49 \to 5.76$ ($P_{95}: 348.9 \to 116.7$) on \texttt{MSCN}. Most notably, on the zero-shot unseen \texttt{GNN-CardEst} architecture, \texttt{AutoGraphIntrospector} and \texttt{UniversalGraphAdapter} cut \texttt{STATS} $P_{95}$ by $43.2\%$ ($36.84 \to 20.93$, $\mathrm{GeoMean}: 5.46 \to 3.54$, $\mathrm{Sev}_{>10\times}^{\mathrm{test}} = 0.00\%$) and slash \texttt{IMDB} $P_{95}$ by $93.8\%$ ($2625.84 \to 163.64$, $\mathrm{Mean}: 958.7 \to 45.4$, $\mathrm{GeoMean}: 19.12 \to 7.14$) without any GNN-specific rules. On star-join \texttt{DistJoin-MADE}, differentiating through Proposition~\ref{prop:join_adjoint}'s smooth unclamped join contraction reduces \texttt{STATS} $P_{95}$ from $10.92 \to 5.04$ ($\mathrm{Sev}_{>10\times}^{\mathrm{test}}=0.00\%$) and slashes \texttt{IMDB} $P_{95}$ by $69.9\%$ ($510.23 \to \mathbf{153.39}$, $P_{50}: 4.61 \to \mathbf{2.59}$, $\mathrm{Mean}: 2604.4 \to \mathbf{395.1}$) with identically zero causal-mask leakage ($0.0$). On \texttt{STATS DistJoin-Transformer}, $P_{95}$ drops by $61.7\%$ ($21.48 \to \mathbf{8.23}$, $P_{99}: 156.88 \to \mathbf{12.87}$, $\mathrm{Sev}_{>10\times}^{\mathrm{test}}=0.00\%$), while on static 6-table \texttt{IMDB DistJoin-Transformer} (which lacks 2D ANPM conditional key modulation), $P_{75}$ compresses slightly ($269.3 \to 266.6$, $\mathrm{Sev}_{>10\times}^{\mathrm{test}} = 0.00\%$) though upper-tail $P_{95}$ shifts mildly ($8285.2 \to 9640.6$). On secondary holdout \texttt{IMDB JOB-light} ($70$ queries), 5-QD geometric mean $P_{95}$ likewise drops by $54.6\%$ ($1281.24 \to \mathbf{581.69}$; median $637.63 \to \mathbf{552.38}$).

\textbf{Failure of SGD Fine-Tuning, Layer-Local Projection, and Out-of-Span Anchor Analysis:} Fig.~\ref{fig:static_box} exposes why iterative SGD (\texttt{ExpReplay\_Adam}, \texttt{EWC\_Adam}, \texttt{DDUp}) and \texttt{AlphaEdit} are hazardous on static checkpoints: on \texttt{ALECE}, \texttt{ExpReplay} and \texttt{DDUp} blow up \texttt{IMDB} $P_{95}$ past $2.0 \times 10^4$ ($P_{99} > 3.3\times 10^6$), while \texttt{AlphaEdit} inflates \texttt{STATS ALECE} $P_{99}$ to $5.33 \times 10^4$ and \texttt{IMDB LW-NN} $P_{95}$ to $22990.60$ ($\mathrm{Sev}_{>10\times}^{\mathrm{test}} = 48.28\%$) due to hidden-covariance rank collapse. Two boundary behaviors merit transparent note: (i) on static \texttt{STATS QueryFormer} and \texttt{MSCN}, where \texttt{Clean\_Baseline} is already tightly calibrated ($P_{95}=15.89$ and $16.83$), surgery improves median $P_{50}$ ($2.32 \to 2.13$ and $2.02 \to 2.01$) and \texttt{QueryFormer} $\mathrm{Mean}$ ($20.6 \to 18.0$) with $\mathrm{Sev}_{>10\times}^{\mathrm{test}} = 0.00\%$ while outperforming \texttt{LIMAO} on all seven \texttt{STATS} architectures ($20.07$ vs.\ $22.94$; $17.53$ vs.\ $18.26$); and (ii) whereas \texttt{STATS} achieves $\mathrm{Sev}_{>10\times}^{\mathrm{test}} = 0.00\%$ on six of seven architectures ($1.25\%$ on \texttt{LW-NN}), holdout $\mathrm{Sev}_{>10\times}^{\mathrm{test}}$ under shared-anchor $\tau_{\mathrm{qreg}}=35\%$ on 6-table \texttt{IMDB} reaches $4.26\%$--$49.43\%$ on range-heavy \texttt{LW-NN}/\texttt{GNN-CardEst}. As analyzed in Section~\ref{sec:layer3}, this stems from sharing $\mathcal{D}_{\mathrm{anc}}$ between $K_{aa}$ and Eq.~\eqref{eq:ray_calibration} when $P \gg n_a$, and is resolved directly in two ways: first, Fig.~\ref{fig:tight_anchor}(c)--(f) shows that tightening $\tau_{\mathrm{qreg}}$ to $10\%$--$20\%$ cuts static \texttt{IMDB} 5-QD $\mathrm{Sev}_{>10\times}^{\mathrm{test}}$ to $1.55\%$--$3.99\%$ (strictly below \texttt{LIMAO}'s $5.49\%$, with $0.00\%$ on \texttt{LW-NN}) while still delivering $+42.8\%$--$+61.4\%$ GeoMean $P_{95}$ reduction; second, holding out a disjoint $20\%$ anchor split from $K_{aa}$ solely for Eq.~\eqref{eq:ray_calibration} (\emph{Split-Anchor} $80\%/20\%$) slashes static \texttt{IMDB} 5-QD mean $\mathrm{Sev}_{>10\times}^{\mathrm{test}}$ by $3.9\times$ at $\tau_{\mathrm{qreg}}=35\%$ ($22.35\% \to \mathbf{5.74\%}$: \texttt{ALECE} $3.74\%$, \texttt{QF} $4.26\%$, \texttt{MSCN} $0.00\%$, \texttt{GNN} $0.00\%$, \texttt{LW-NN} $20.69\%$ at $P_{95}=827.4$) and to $\mathbf{2.58\%}$ at $\tau_{\mathrm{qreg}}=20\%$ while preserving $513.0$--$651.7$ GeoMean $P_{95}$ (vs.\ \texttt{LIMAO} $1204.2$). Even at default $\tau_{\mathrm{qreg}}=35\%$, static \texttt{IMDB} \texttt{DuckDB 2.0.1} execution time drops from $135.50\text{s} \to \mathbf{126.08\text{s}}$ ($42$ speedups vs.\ $17$ regressions; Table~\ref{tab:e2e}).

\begin{figure*}[!t]
\centering
\includegraphics[width=0.90\textwidth]{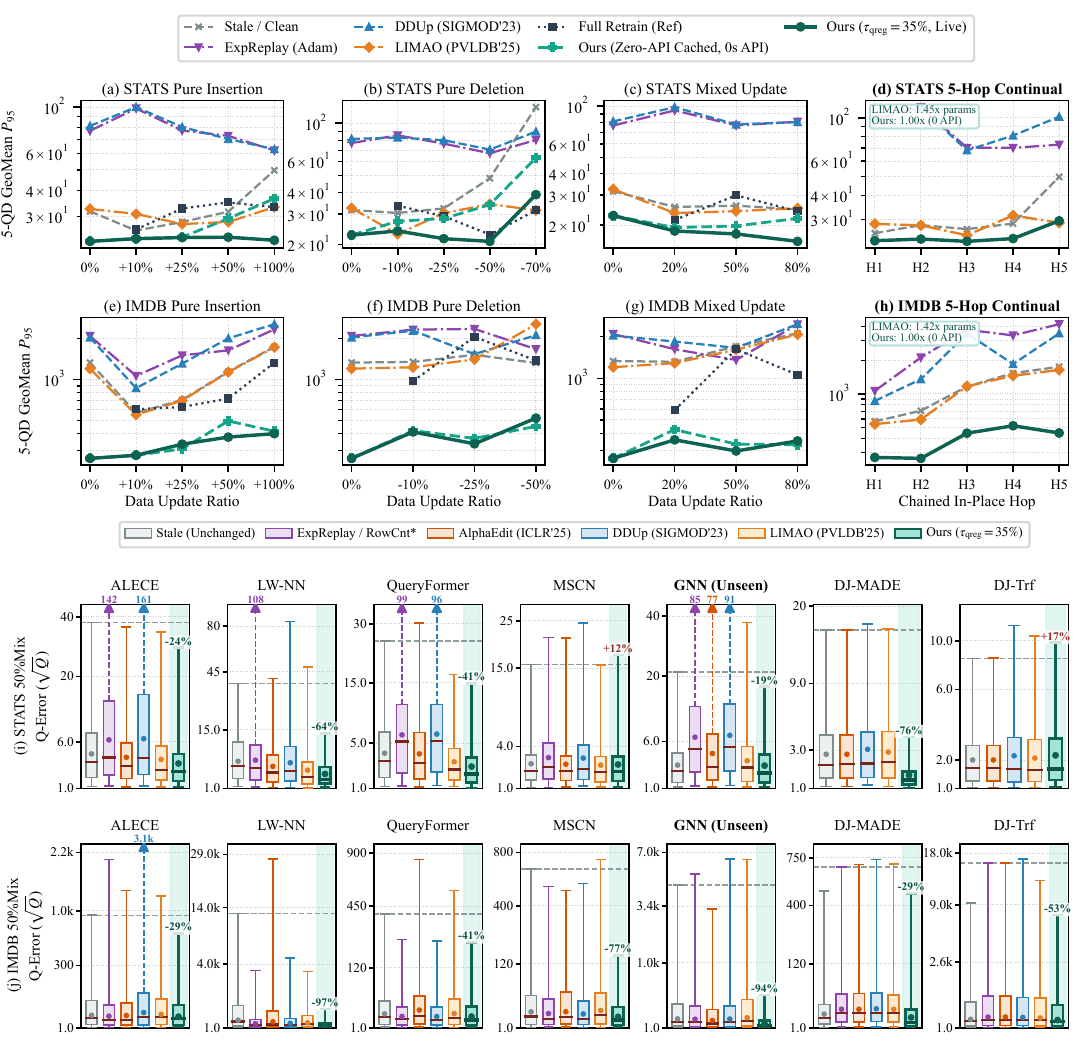}
\caption{Dynamic data-drift adaptation: (a)--(c), (e)--(g) single-hop 5-QD GeoMean holdout $P_{95}$ across update ratios (live vs.\ zero-API cached replay); (d), (h) chained 5-hop continual in-place drift ($\Theta_0 \to \dots \to \Theta_5$, $0$ API); (i)--(j) per-query holdout Q-error boxplots ($\sqrt{Q}$ scale; $\pm X\%$: \textbf{Ours} $P_{95}$ change vs.\ \texttt{Stale}/\texttt{RowCnt}) under $50\%$ mixed drift across all 7 models.}
\label{fig:drift}
\end{figure*}

\begin{table*}[!t]
\centering
\caption{Dynamic Data-Drift Adaptation on \texttt{STATS} ($11$ Ratios) and 36.2M-Row \texttt{IMDB} ($10$ Ratios) Across Invariant Estimator Cohorts.}
\label{tab:drift}
\setlength{\tabcolsep}{3.9pt}
\renewcommand{\arraystretch}{0.96}
\scriptsize
\resizebox{\textwidth}{!}{%
\begin{tabular}{ll rrrrr rrrrr}
\toprule
\multicolumn{12}{l}{\textbf{Part A: Uniform 5-Estimator Query-Driven (QD) Cohort (\texttt{ALECE}, \texttt{LW-NN}, \texttt{QueryFormer}, \texttt{MSCN}, \texttt{GNN-CardEst})}} \\
\midrule
\multirow{2}{*}{\textbf{Drift Regime}} & \multirow{2}{*}{\textbf{Maintenance Method}} & \multicolumn{5}{c}{\textbf{\texttt{STATS} Dynamic Drift ($11$ Ratios, Unseen-350)}} & \multicolumn{5}{c}{\textbf{\texttt{IMDB} 36.2M Dynamic Drift ($10$ Ratios, Unseen-800)}} \\
\cmidrule(lr){3-7} \cmidrule(lr){8-12}
 & & $N_{\mathrm{task}}$ & Geo $P_{95}$ & Med $P_{95}$ & Geo $P_{50}$ & $\mathrm{Sev}_{>10\times}^{\mathrm{test}}$ & $N_{\mathrm{task}}$ & Geo $P_{95}$ & Med $P_{95}$ & Geo $P_{50}$ & $\mathrm{Sev}_{>10\times}^{\mathrm{test}}$ \\
\midrule
\multirow{8}{*}{All Dynamic Drift Regimes}
 & \texttt{Stale\_Unchanged} & 55 & 35.40 & 33.17 & 3.34 & \textbf{0.00\%} & 50 & 1264.31 & 1069.54 & 11.14 & \textbf{0.00\%} \\
 & \texttt{ExpReplay\_Adam} & 55 & 78.65 & 92.11 & 3.60 & 13.23\% & 50 & 1774.04 & 2225.36 & 11.17 & 19.49\% \\
 & \texttt{AlphaEdit} (ICLR'25) & 55 & 42.40 & 38.74 & 2.85 & 5.78\% & 50 & 1537.53 & 1493.66 & 9.95 & 25.62\% \\
 & \texttt{DDUp} (SIGMOD'23) & 55 & 80.53 & 95.78 & 3.64 & 13.55\% & 50 & 1786.16 & 2449.49 & 11.29 & 18.63\% \\
 & \texttt{LIMAO} (PVLDB'25) & 55 & 28.07 & 28.01 & 2.53 & 2.44\% & 50 & 1307.02 & 1041.93 & 11.37 & 4.97\% \\
 & \texttt{Full\_Retrain\_Ref} & 55 & 28.65 & 28.70 & 2.73 & 6.75\% & 50 & 1003.73 & 897.48 & 11.09 & 18.38\% \\
 & \textbf{Ours (Zero-API Cached, $0\text{s}$ API)} & 55 & 27.98 & 24.60 & 2.72 & 1.59\% & 50 & 377.86 & 387.63 & 6.76 & 13.45\% \\
 & \textbf{Ours ($\tau_{\mathrm{qreg}}=35\%$, Live)} & 55 & \textbf{22.28} & \textbf{20.57} & \textbf{2.35} & 2.18\% & 50 & \textbf{361.90} & \textbf{378.47} & \textbf{6.74} & 12.50\% \\
\midrule
\multirow{5}{*}{Pure Insertion ($+10\%..+100\%$)}
 & \texttt{Stale\_Unchanged} & 20 & 32.60 & 31.07 & 2.76 & \textbf{0.00\%} & 20 & 947.66 & 1034.98 & 9.23 & \textbf{0.00\%} \\
 & \texttt{LIMAO} (PVLDB'25) & 20 & 29.82 & 29.17 & 2.47 & 1.57\% & 20 & 934.04 & 903.20 & 9.48 & 4.84\% \\
 & \texttt{Full\_Retrain\_Ref} & 20 & 31.47 & 35.08 & 2.96 & 5.30\% & 20 & 779.60 & 830.72 & 9.63 & 15.30\% \\
 & \textbf{Ours (Zero-API Cached)} & 20 & 27.76 & 26.54 & 2.47 & 0.97\% & 20 & 365.32 & 396.70 & 6.63 & 6.67\% \\
 & \textbf{Ours ($\tau_{\mathrm{qreg}}=35\%$, Live)} & 20 & \textbf{23.48} & \textbf{22.66} & \textbf{2.27} & 1.14\% & 20 & \textbf{344.55} & \textbf{372.95} & \textbf{6.40} & 7.45\% \\
\midrule
\multirow{5}{*}{Pure Deletion ($-10\%..-70\%/-50\%$)}
 & \texttt{Stale\_Unchanged} & 20 & 49.28 & 45.39 & 4.53 & \textbf{0.00\%} & 15 & 1395.31 & 1729.64 & 11.43 & \textbf{0.00\%} \\
 & \texttt{LIMAO} (PVLDB'25) & 20 & 29.50 & 27.43 & 2.72 & 3.04\% & 15 & 1641.65 & 2347.47 & 12.74 & 7.38\% \\
 & \texttt{Full\_Retrain\_Ref} & 20 & 28.99 & 29.89 & 2.56 & 12.11\% & 15 & 1405.44 & 1065.99 & 13.39 & 19.64\% \\
 & \textbf{Ours (Zero-API Cached)} & 20 & 35.90 & 29.01 & 3.41 & 1.94\% & 15 & \textbf{413.39} & \textbf{450.80} & \textbf{6.93} & 17.23\% \\
 & \textbf{Ours ($\tau_{\mathrm{qreg}}=35\%$, Live)} & 20 & \textbf{25.49} & \textbf{22.04} & \textbf{2.61} & 3.73\% & 15 & 416.91 & 595.06 & 7.06 & 16.54\% \\
\midrule
\multirow{5}{*}{Mixed Update ($20\%, 50\%, 80\%$)}
 & \texttt{Stale\_Unchanged} & 15 & 25.41 & 25.15 & 2.89 & \textbf{0.00\%} & 15 & 1682.54 & 929.14 & 13.97 & \textbf{0.00\%} \\
 & \texttt{LIMAO} (PVLDB'25) & 15 & 24.24 & 22.39 & 2.36 & 2.80\% & 15 & 1628.69 & 1264.73 & 12.93 & 2.74\% \\
 & \texttt{Full\_Retrain\_Ref} & 15 & 24.89 & 22.36 & 2.68 & 1.54\% & 15 & 1004.02 & 938.95 & 11.08 & 21.23\% \\
 & \textbf{Ours (Zero-API Cached)} & 15 & 20.29 & 18.87 & 2.27 & 1.94\% & 15 & 361.28 & \textbf{373.47} & \textbf{6.76} & 18.72\% \\
 & \textbf{Ours ($\tau_{\mathrm{qreg}}=35\%$, Live)} & 15 & \textbf{17.37} & \textbf{17.16} & \textbf{2.15} & 1.52\% & 15 & \textbf{335.41} & 374.10 & 6.90 & 15.21\% \\
\midrule
\multicolumn{12}{l}{\textbf{Part B: Star-Join DD Cohort, Non-Star Cyclic/Multi-Key Joins, \texttt{JOB-light} (Unseen-70), and Native Refreshes (GeoMean $P_{95}$)}} \\
\midrule
\textbf{Cohort / Holdout Workload} & \textbf{Dataset ($N_{\mathrm{task}}$)} & \multicolumn{2}{r}{\texttt{Stale} / \texttt{RowCnt}} & \multicolumn{2}{r}{\texttt{Native} / \texttt{AlphaEdit}} & \multicolumn{2}{r}{\texttt{DDUp} (SIGMOD'23)} & \multicolumn{2}{r}{\texttt{LIMAO} (PVLDB'25)} & \texttt{Retrain} & \textbf{Ours ($\tau=35\%$)} \\
\midrule
2-DD Star Cohort (\texttt{MADE}+\texttt{Trf}) & \texttt{STATS} ($N=20$) & \multicolumn{2}{r}{14.34 / 13.60} & \multicolumn{2}{r}{13.02 (\texttt{IncNLL})} & \multicolumn{2}{r}{17.18} & \multicolumn{2}{r}{13.53} & 12.40 & \textbf{4.97} \\
\texttt{DistJoin-MADE} (All 7 / $+25\%$ Ins$^\dagger$) & \texttt{IMDB} ($N=7 / 1$) & \multicolumn{2}{r}{428.1 / 744.9} & \multicolumn{2}{r}{1428.0 (\texttt{IncNLL})} & \multicolumn{2}{r}{857.5} & \multicolumn{2}{r}{965.5} & 429.3$^\dagger$ & \textbf{221.8} / \textbf{127.1}$^\dagger$ \\
\texttt{DistJoin-Trf} (All 7 / $+25\%$ Ins$^\dagger$) & \texttt{IMDB} ($N=7 / 1$) & \multicolumn{2}{r}{\textbf{7962.5} / 16979.2} & \multicolumn{2}{r}{16819.7 (\texttt{IncNLL})} & \multicolumn{2}{r}{15977.5} & \multicolumn{2}{r}{15006.7} & 8434.2$^\dagger$ & 8368.2 / 7554.5$^\dagger$ \\
Non-Star Cyclic/MultiKey (5 QD) & \texttt{STATS} ($N=55$) & \multicolumn{2}{r}{49.53 (\texttt{Stale})} & \multicolumn{2}{r}{55.01 (\texttt{AlphaEdit})} & \multicolumn{2}{r}{131.64} & \multicolumn{2}{r}{42.38} & 37.75 & \textbf{31.45} \\
\texttt{JOB-light} Unseen-70 (5 QD Drift) & \texttt{IMDB} ($N=50$) & \multicolumn{2}{r}{1525.0 (\texttt{Stale})} & \multicolumn{2}{r}{1579.0 (\texttt{AlphaEdit})} & \multicolumn{2}{r}{1777.0} & \multicolumn{2}{r}{1129.5} & 718.1 & \textbf{584.1} \\
\texttt{ALECE} vs.\ \texttt{ALECE\_HistRefresh} & \texttt{STATS}/\texttt{IMDB} ($11/10$) & \multicolumn{2}{r}{48.86 / 1075.3} & \multicolumn{2}{r}{48.76 / 958.6} & \multicolumn{2}{r}{172.4 / 4860.8} & \multicolumn{2}{r}{42.60 / 1402.0} & 49.56 / 1661.5 & \textbf{31.87 / 536.6} \\
\texttt{LW-NN} vs.\ \texttt{LWNN\_SketchRefresh} & \texttt{STATS}/\texttt{IMDB} ($11/10$) & \multicolumn{2}{r}{34.50 / 4070.8} & \multicolumn{2}{r}{34.24 / 4028.6} & \multicolumn{2}{r}{101.0 / 4022.2} & \multicolumn{2}{r}{32.23 / 2161.7} & 34.19 / 2256.4 & \textbf{23.73 / 586.6} \\
Sequential 5-Hop Continual (5 QD) & \texttt{STATS}/\texttt{IMDB} ($25/25$) & \multicolumn{2}{r}{30.78 / 1046.8} & \multicolumn{2}{r}{83.31 / 2589.4 (\texttt{ER})} & \multicolumn{2}{r}{91.25 / 1916.1} & \multicolumn{2}{r}{28.34 / 976.5 ($1.4\times P$)} & --- & \textbf{24.72 / 377.0} ($1.0\times P$) \\
\bottomrule
\multicolumn{12}{l}{\parbox{0.975\textwidth}{\vspace{2pt}\scriptsize $^\dagger$On 36.2M-row \texttt{IMDB}, full 6-table DD retraining ($878.7\text{s}$ for \texttt{MADE}) is evaluated on the matched $+25\%$ insertion snapshot ($80\% \to 100\%$ full DB, $N=1$), where \textbf{Ours} slashes $P_{95}$ to $\mathbf{127.06}$ vs.\ $429.26$ (\texttt{Retrain}), $430.74$ (\texttt{DDUp}), $458.30$ (\texttt{LIMAO}), and $520.07$ (\texttt{Stale}) on \texttt{DistJoin-MADE} ($7554.5$ vs.\ $8434.2$ \texttt{Retrain} and $10574.5$ \texttt{Stale} on \texttt{DistJoin-Trf}; \texttt{IncNLL} reaches $6352.7$ on $+25\%$ insertion). Across all $7$ DD drift snapshots, active-key survival renormalization and closed-form surgery lower \texttt{DistJoin-MADE} GeoMean $P_{95}$ to $\mathbf{221.79}$ (beating both frozen \texttt{Stale} $428.05$ and \texttt{RowCnt} $744.90$) and \texttt{DistJoin-Trf} to $8368.19$ (vs.\ $15006.7$--\texttt{RowCnt} $16979.2$).}}
\end{tabular}%
}
\end{table*}

\subsection{Multi-Ratio Dynamic Data Drift Adaptation (Q2)}
\label{sec:exp_drift}

Fig.~\ref{fig:drift} and Table~\ref{tab:drift} evaluate dynamic adaptation across all $21$ single-hop drifted snapshots plus $5$-hop continual drift chains. To guarantee cohort-composition invariance across update ratios, Fig.~\ref{fig:drift}(a)--(h) and Table~\ref{tab:drift}A aggregate strictly over the uniform 5-estimator QD cohort ($N=55$ single-hop tasks on \texttt{STATS}, $N=50$ on \texttt{IMDB}), complemented by per-architecture box-and-whisker distributions under $50\%$ mixed drift across all seven models in Fig.~\ref{fig:drift}(i)--(j) and specialized cohorts in Table~\ref{tab:drift}B.

\textbf{Consistent Domination Across Insertion, Deletion, and Mixed Regimes:} Across all $153$ primary tasks ($82$ \texttt{STATS} $+$ $71$ \texttt{IMDB}), our framework outperforms or ties \texttt{DDUp} on $150/153$ ($98.0\%$) tasks, \texttt{ExpReplay\_Adam} on $112/115$ ($97.4\%$), warm/catalog-refreshed baselines on $143/153$ ($93.5\%$; $138/153$ or $90.2\%$ vs.\ frozen \texttt{Base}/\texttt{Stale}), \texttt{AlphaEdit} on $143/153$ ($93.5\%$), \texttt{LIMAO} on $137/153$ ($89.5\%$), and \texttt{Full\_Retrain\_Ref} on $108/127$ ($85.0\%$). On the uniform 5-QD drift cohort (Table~\ref{tab:drift}A), live Pareto surgery lowers geometric mean holdout $P_{95}$ on \texttt{STATS} from $35.40$ (\texttt{Stale}), $28.65$ (\texttt{Full\_Retrain\_Ref}), and $28.07$ (\texttt{LIMAO}) to \textbf{$22.28$} (median $20.57$, $\mathrm{Sev}_{>10\times}^{\mathrm{test}}=2.18\%$), and on 36.2M-row \texttt{IMDB} from $1264.31$ (\texttt{Stale}), $1307.02$ (\texttt{LIMAO}), and $1003.73$ (\texttt{Full\_Retrain\_Ref}) to \textbf{$361.90$} ($3.49\times$ lower than \texttt{Stale} and $2.77\times$ lower than full retraining). On secondary holdout \texttt{IMDB JOB-light} ($N=50$ drift tasks, Table~\ref{tab:drift}B), geometric mean $P_{95}$ drops from $1525.0$ (\texttt{Stale}) and $718.1$ (\texttt{Retrain}) to \textbf{$584.1$} with $6.14\%$ severe anchor degradation (vs.\ $11.18\%$--$32.93\%$ for baselines). Full retraining optimizes unweighted global MSE over thousands of routine queries—leaving skewed tail conjunctions under-calibrated and incurring $18.38\%$ anchor $\mathrm{Sev}_{>10\times}^{\mathrm{test}}$ from random re-initialization—whereas Fig.~\ref{fig:drift}(i)--(j) shows that our functional Schur complement compresses $[P_{25}, P_{75}]$, $P_{95}$, and $P_{99}$ across architectures simultaneously.

\textbf{Non-Star Cyclic Joins, Native Refreshes, and Sequential 5-Hop Continual Drift:} On the non-star \texttt{STATS-Cyclic/MultiKey} workload ($N=55$ drift tasks, Table~\ref{tab:drift}B), surgery lowers geometric mean $P_{95}$ from $49.53 \to \mathbf{31.45}$ ($\mathrm{Sev}_{>10\times}^{\mathrm{test}}=1.41\%$), surpassing \texttt{LIMAO} ($42.38$) and \texttt{Full\_Retrain\_Ref} ($37.75$). Refreshing input histograms alone in \texttt{ALECE\_HistRefresh} ($48.86 \to 48.76$ on \texttt{STATS}; $1075.3 \to 958.6$ on \texttt{IMDB}) or sketches in \texttt{LWNN\_SketchRefresh} ($4070.8 \to 4028.6$ on \texttt{IMDB}) leaves internal cross-attention and MLP weights stale; closed-form internal weight surgery reduces $P_{95}$ further to \textbf{$31.87$ / $536.6$} on \texttt{ALECE} and \textbf{$23.73$ / $586.6$} on \texttt{LW-NN}. Furthermore, chaining five consecutive chronological drift hops in-place ($\Theta_0 \to \Theta_1 \to \dots \to \Theta_5$ across $+10\%$ Ins $\to +25\%$ Ins $\to 20\%$ Mix $\to 50\%$ Mix $\to +100\%$ Full without resetting to $\Theta_0$; Fig.~\ref{fig:drift}d, \ref{fig:drift}h and Table~\ref{tab:drift}B) confirms non-divergent lifelong operation: sequential \texttt{DDUp} and \texttt{ExpReplay} accumulate gradient forgetting ($1916.1$ and $2589.4$ 25-hop GeoMean $P_{95}$ on \texttt{IMDB}, $\mathrm{Sev}_{>10\times}^{\mathrm{test}} > 25\%$), and \texttt{LIMAO} inflates parameter count to 5-QD mean $1.45\times$/$1.42\times$ (up to $3.08\times$--$3.22\times$ on \texttt{GNN-CardEst}) by Hop $5$ ($28.34$ / $976.5$ GeoMean $P_{95}$), whereas zero-API sequential surgery achieves the lowest 25-hop GeoMean $P_{95}$ on both \texttt{STATS} ($\mathbf{24.72}$, $\mathrm{Sev}_{>10\times}^{\mathrm{test}}=1.67\%$) and \texttt{IMDB} ($\mathbf{377.0}$, Hop-5 $P_{95}=449.3$ vs.\ \texttt{Stale} $1744.7$ and \texttt{LIMAO} $1635.8$) at strictly $1.000\times$ parameter count and $0\text{s}$ API latency.

\textbf{Star-Join DD Drift and Active-Key Survival Renormalization:} On \texttt{STATS} DD drift ($N=20$ tasks), our unified differentiable star-join graph cuts geometric mean $P_{95}$ by $65.3\%$, from $14.34$ (\texttt{Stale}) and $12.40$ (\texttt{Full\_Retrain\_Ref}) to \textbf{$4.97$} ($\mathrm{Sev}_{>10\times}^{\mathrm{test}}=0.05\%$; Fig.~\ref{fig:drift}i shows \texttt{DistJoin-MADE} $P_{95}$ dropping from $16.19 \to 3.93$ under $50\%$ mixed drift). On 6-table \texttt{IMDB} DD drift, refreshing catalog row counts $|T_t|$ without masking purged foreign keys (\texttt{RowCount\_Refresh\_Only}) inflates 7-snapshot geometric mean $P_{95}$ from $428.05 \to 744.90$ (\texttt{MADE}) and $7962.5 \to 16979.2$ (\texttt{Transformer}), and per-table updaters (\texttt{IncNLL}, \texttt{AlphaEdit}, \texttt{DDUp}, \texttt{LIMAO}) remain at $752.7$--$1428.0$. Combining Proposition~\ref{prop:join_adjoint}'s active-key survival renormalization ($Z_t^{\mathrm{act}}$) with live-Jacobian Schur-GCV surgery slashes \texttt{DistJoin-MADE} 7-snapshot geometric mean $P_{95}$ to \textbf{$221.79$} (beating both frozen \texttt{Stale} $428.05$ and \texttt{RowCnt} $744.90$) and \texttt{DistJoin-Transformer} to $8368.19$ (vs.\ $15006.7$--\texttt{RowCnt} $16979.2$), while outperforming \texttt{Full\_Retrain\_Ref} on the matched $+25\%$ insertion snapshot ($\mathbf{127.06}$ vs.\ $429.26$ on \texttt{MADE}; $7554.5$ vs.\ $8434.2$ on \texttt{Transformer}).

\begin{figure*}[!t]
\centering
\includegraphics[width=0.88\textwidth]{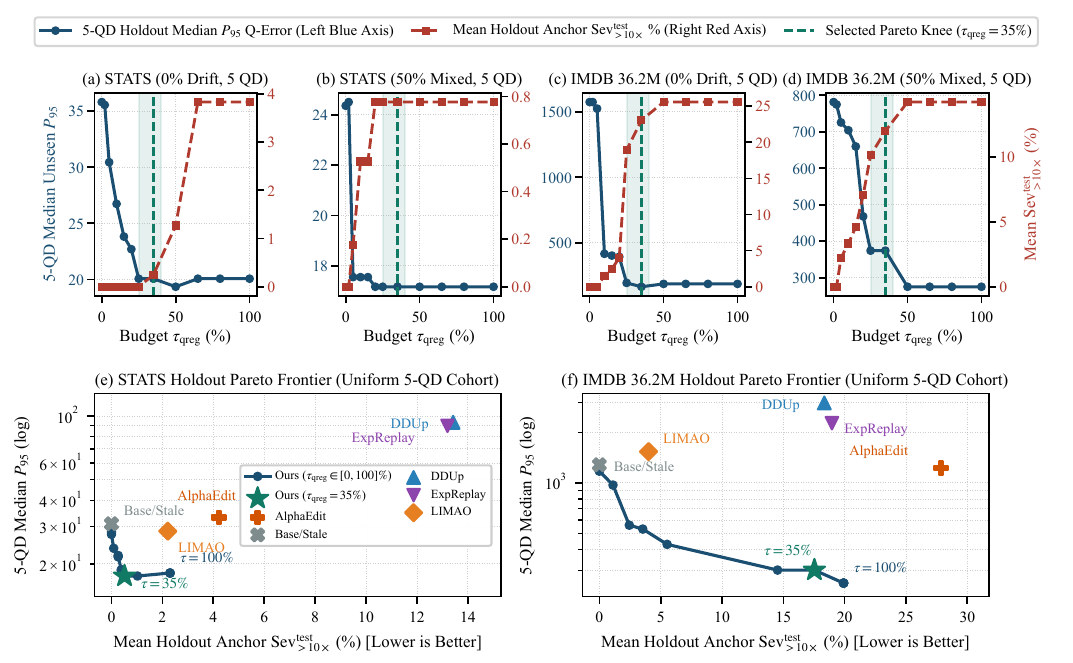}
\caption{Anchor-budget sensitivity ($\tau_{\mathrm{qreg}} \in [0\%, 100\%]$, 5-QD cohort): (a)--(d) holdout median $P_{95}$ vs.\ $\mathrm{Sev}_{>10\times}^{\mathrm{test}}$; (e)--(f) holdout Pareto frontier ($\tau_{\mathrm{qreg}}=35\%$ knee).}
\label{fig:pareto}
\end{figure*}

\subsection{Pareto Anchor-Budget Sensitivity and Physical SQL Execution in DuckDB 2.0.1 (Q3)}
\label{sec:exp_e2e}

\textbf{Continuous Pareto Frontier Over Uniform 5-QD Cohorts:} Fig.~\ref{fig:pareto}(a)--(f) sweeps validation anchor budget $\tau_{\mathrm{qreg}} \in [0\%, 100\%]$ strictly over the uniform 5-QD cohort. First, Fig.~\ref{fig:pareto}(e)--(f) demonstrates strict Pareto dominance over \texttt{ExpReplay}, \texttt{DDUp}, \texttt{LIMAO}, and \texttt{AlphaEdit} across the entire anchor-stability spectrum: even at $\tau_{\mathrm{qreg}}=0\%$ ($\mathrm{Sev}_{>10\times}^{\mathrm{test}}=0.00\%$ across all four panels), ray-calibrated surgery achieves free tail $P_{95}$ reductions with zero catastrophic anchor drift. Second, $\tau_{\mathrm{qreg}} = 35\%$ forms a consistent Pareto knee: on static \texttt{STATS} (Fig.~\ref{fig:pareto}a) it matches $\tau_{\mathrm{qreg}}=100\%$ 5-QD median $P_{95}$ ($20.06$) while slashing mean $\mathrm{Sev}_{>10\times}^{\mathrm{test}}$ by $15.3\times$ ($3.83\% \to 0.25\%$), and on static \texttt{IMDB} (Fig.~\ref{fig:pareto}c) it achieves \emph{lower} 5-QD holdout median $P_{95}$ than unconstrained $\tau_{\mathrm{qreg}}=100\%$ ($163.64$ vs.\ $185.44$, matching Table~\ref{tab:static} identically) by regularizing excessive nonlinear weight steps, while cutting mean severe holdout anchor degradation across all $82$ \texttt{STATS} tasks by more than half ($3.20\% \to \mathbf{1.49\%}$).

\begin{figure*}[!t]
\centering
\includegraphics[width=0.88\textwidth]{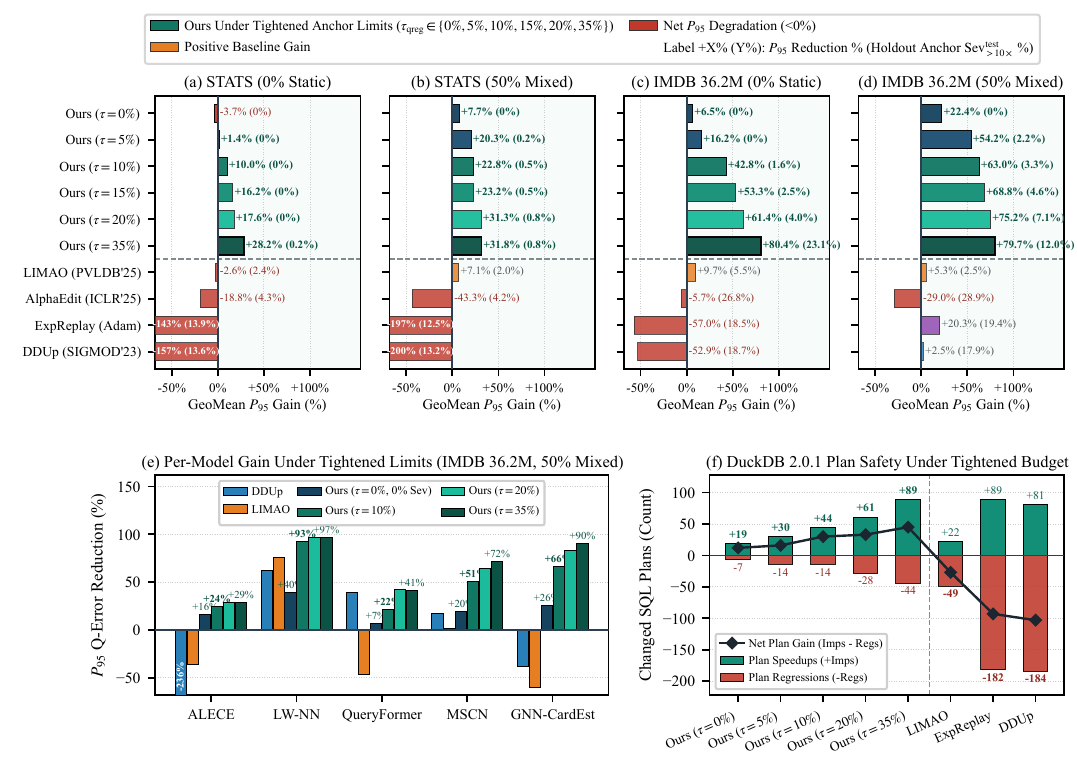}
\caption{Performance gains under tightened anchor-degradation limits ($\tau_{\mathrm{qreg}} \in \{0\%, 5\%, 10\%, 15\%, 20\%, 35\%\}$) vs.\ baselines: (a)--(d) 5-QD GeoMean $P_{95}$ reduction and holdout $\mathrm{Sev}_{>10\times}^{\mathrm{test}}$; (e) per-model gains on \texttt{IMDB} ($50\%$ mixed); (f) \texttt{DuckDB 2.0.1} plan speedups vs.\ regressions ($20$ groups).}
\label{fig:tight_anchor}
\end{figure*}

\textbf{Performance Gains Under Strictly Tightened Anchor-Degradation Limits:} To directly compare against conservative baselines under matched or stricter anchor stability, Fig.~\ref{fig:tight_anchor} progressively tightens $\tau_{\mathrm{qreg}}$ from $35\%$ down to $0\%$. Across all four regimes in Fig.~\ref{fig:tight_anchor}(a)--(d), tightening $\tau_{\mathrm{qreg}}$ to $5\%$--$10\%$ enforces holdout severe anchor degradation strictly lower than or comparable to the most conservative baseline \texttt{LIMAO} while yielding $3.2\times$--$11.9\times$ larger geometric mean $P_{95}$ reductions: (i) on \texttt{STATS} static, where every baseline degrades GeoMean $P_{95}$ (\texttt{LIMAO} $-2.6\%$ at $2.4\%$ $\mathrm{Sev}_{>10\times}^{\mathrm{test}}$; \texttt{AlphaEdit}--\texttt{DDUp} $-18.8\%$ to $-156.9\%$), $\tau_{\mathrm{qreg}}=10\%$ and $15\%$ cut GeoMean $P_{95}$ by $+10.0\%$ and $+16.2\%$ with $\mathbf{0.0\%}$ severe anchor regressions; (ii) on \texttt{STATS} $50\%$ mixed drift, even $\tau_{\mathrm{qreg}}=0\%$ ($\mathbf{0.0\%}$ $\mathrm{Sev}_{>10\times}^{\mathrm{test}}$, $0.8\%$ $\mathrm{QReg}_{\mathrm{anc}}^{\mathrm{test}}$) surpasses \texttt{LIMAO} ($+7.7\%$ vs.\ $+7.1\%$), and $\tau_{\mathrm{qreg}}=10\%$ reaches $+22.8\%$ at $0.5\%$ $\mathrm{Sev}_{>10\times}^{\mathrm{test}}$ ($3.8\times$ lower than \texttt{LIMAO}'s $2.0\%$); (iii) on 36.2M-row \texttt{IMDB} static, $\tau_{\mathrm{qreg}}=10\%$ and $20\%$ achieve $+42.8\%$ and $+61.4\%$ GeoMean $P_{95}$ reductions at $1.55\%$ and $3.99\%$ $\mathrm{Sev}_{>10\times}^{\mathrm{test}}$—both strictly outperforming \texttt{LIMAO} ($+9.7\%$ gain at $5.49\%$ $\mathrm{Sev}_{>10\times}^{\mathrm{test}}$) in error reduction \emph{and} anchor preservation simultaneously; and (iv) on \texttt{IMDB} $50\%$ mixed drift, $\tau_{\mathrm{qreg}}=0\%$ ($\mathbf{0.0\%}$ $\mathrm{Sev}_{>10\times}^{\mathrm{test}}$ across all five models, Fig.~\ref{fig:tight_anchor}e) already achieves $+22.4\%$ GeoMean $P_{95}$ reduction—beating \texttt{ExpReplay} ($+20.3\%$ at $19.4\%$ $\mathrm{Sev}_{>10\times}^{\mathrm{test}}$), \texttt{LIMAO} ($+5.3\%$ at $2.5\%$), \texttt{DDUp} ($+2.5\%$), and \texttt{AlphaEdit} ($-29.0\%$)—while $\tau_{\mathrm{qreg}}=5\%$ delivers $+54.2\%$ gain ($10.2\times$ \texttt{LIMAO}) at strictly lower anchor degradation ($2.22\% < 2.53\%$). In \texttt{DuckDB 2.0.1} across the $20$ evaluated workload-model groups ($1{,}870$ executed queries, Fig.~\ref{fig:tight_anchor}f), all continual-learning baselines suffer negative net plan shifts (\texttt{LIMAO} $+22/-49$, \texttt{ExpReplay} $+89/-182$, \texttt{DDUp} $+81/-184$), whereas every tightened setting $\tau_{\mathrm{qreg}} \in [0\%, 35\%]$ maintains positive net plan gains ($+12$ to $+45$), with $\tau_{\mathrm{qreg}}=10\%$ cutting regressions to $14$ ($3.5\times$ fewer than \texttt{LIMAO} and $13\times$ fewer than \texttt{DDUp}) against $44$ plan speedups.

\begin{table}[!t]
\centering
\caption{Static ($5$ Groups), Drifted ($15$ Groups), and Total ($20$ Groups) SQL Execution Latency in \texttt{DuckDB 2.0.1}.}
\label{tab:e2e}
\setlength{\tabcolsep}{3.0pt}
\renewcommand{\arraystretch}{1.04}
\scriptsize
\begin{tabular}{ll rrrrrr}
\toprule
\textbf{Split} & \textbf{Method} & $T_{\mathrm{exec}}$ & $T_{\mathrm{plan}}$ & \textbf{Tot(s)} & $P_{95}$(ms) & \textbf{Reg} & \textbf{Imp} \\
\midrule
\multicolumn{8}{l}{\emph{\texttt{STATS} (\texttt{threads=1}; Static, $+50\%$ Ins, $-50\%$ Del, $50\%$ Mix)}} \\
\multirow{4}{*}{Stat(5)}
 & \texttt{Clean\_Base} & 6.81 & 5.78 & 12.59 & \textbf{44.14} & 0 & 0 \\
 & \texttt{DDUp} (SIGMOD'23) & 9.19 & 5.63 & 14.82 & 45.82 & 73 & \textbf{15} \\
 & Ours ($\tau{=}100\%$) & 8.42 & \textbf{4.96} & 13.38 & 48.14 & 38 & \textbf{15} \\
 & \textbf{Ours ($\tau{=}35\%$)} & \textbf{6.82} & 5.57 & \textbf{12.39} & 44.91 & \textbf{10} & 9 \\
\cmidrule(lr){1-8}
\multirow{5}{*}{Drift(15)}
 & \texttt{Stale\_Unchg} & 12.88 & 14.99 & 27.87 & 25.43 & 0 & 0 \\
 & \texttt{DDUp} (SIGMOD'23) & 14.38 & 14.82 & 29.20 & 26.83 & 165 & \textbf{55} \\
 & \texttt{LIMAO} (PVLDB'25) & 12.88 & 16.34 & 29.22 & 25.74 & \textbf{22} & 15 \\
 & Ours ($\tau{=}100\%$) & \textbf{12.54} & \textbf{14.50} & \textbf{27.04} & \textbf{24.11} & 52 & 48 \\
 & \textbf{Ours ($\tau{=}35\%$)} & 12.90 & 14.88 & 27.78 & 25.04 & 57 & 48 \\
\cmidrule(lr){1-8}
\multirow{6}{*}{All(20)}
 & \texttt{Base} / \texttt{Stale} & 19.68 & 20.77 & 40.46 & 30.11 & 0 & 0 \\
 & \texttt{ExpReplay} & 24.27 & 20.57 & 44.85 & 31.79 & 225 & \textbf{72} \\
 & \texttt{DDUp} (SIGMOD'23) & 23.57 & 20.45 & 44.02 & 31.58 & 238 & 70 \\
 & \texttt{LIMAO} (PVLDB'25) & \textbf{19.66} & 22.50 & 42.16 & 30.11 & \textbf{27} & 21 \\
 & Ours ($\tau{=}100\%$) & 20.96 & \textbf{19.46} & 40.42 & 30.11 & 90 & 63 \\
 & \textbf{Ours ($\tau{=}35\%$)} & 19.73 & 20.45 & \textbf{40.17} & \textbf{30.00} & 67 & 57 \\
\midrule
\multicolumn{8}{l}{\emph{\texttt{IMDB} 36.2M (\texttt{threads=4}; Static, $+50\%$ Ins, $-25\%$ Del, $50\%$ Mix)}} \\
\multirow{5}{*}{Stat(5)}
 & \texttt{Clean\_Base} & 135.50 & 4.54 & 140.04 & 979.98 & 0 & 0 \\
 & \texttt{DDUp} (SIGMOD'23) & 140.57 & \textbf{4.39} & 144.96 & 1143.8 & 32 & 13 \\
 & \texttt{LIMAO} (PVLDB'25) & 135.86 & 4.90 & 140.76 & 980.1 & 18 & 3 \\
 & Ours ($\tau{=}100\%$) & \textbf{120.44} & 4.40 & \textbf{124.85} & 906.62 & 28 & 38 \\
 & \textbf{Ours ($\tau{=}35\%$)} & 126.08 & 4.51 & 130.59 & \textbf{816.78} & \textbf{17} & \textbf{42} \\
\cmidrule(lr){1-8}
\multirow{5}{*}{Drift(15)}
 & \texttt{Stale\_Unchg} & 322.09 & 13.80 & 335.88 & 727.99 & 0 & 0 \\
 & \texttt{DDUp} (SIGMOD'23) & 341.36 & \textbf{13.32} & 354.68 & 711.54 & 85 & 57 \\
 & \texttt{LIMAO} (PVLDB'25) & 361.07 & 14.87 & 375.94 & 762.90 & 50 & 24 \\
 & Ours ($\tau{=}100\%$) & \textbf{308.08} & 13.34 & \textbf{321.43} & 698.60 & 44 & \textbf{70} \\
 & \textbf{Ours ($\tau{=}35\%$)} & 323.04 & 13.44 & 336.48 & \textbf{688.05} & \textbf{40} & 67 \\
\cmidrule(lr){1-8}
\multirow{6}{*}{All(20)}
 & \texttt{Base} / \texttt{Stale} & 457.59 & 18.34 & 475.93 & 790.99 & 0 & 0 \\
 & \texttt{ExpReplay} & 490.70 & 18.25 & 508.95 & 844.64 & 112 & 68 \\
 & \texttt{DDUp} (SIGMOD'23) & 481.93 & \textbf{17.71} & 499.64 & 819.59 & 117 & 70 \\
 & \texttt{LIMAO} (PVLDB'25) & 496.93 & 19.77 & 516.70 & 817.19 & 68 & 27 \\
 & Ours ($\tau{=}100\%$) & \textbf{428.53} & 17.75 & \textbf{446.28} & 750.61 & 72 & 108 \\
 & \textbf{Ours ($\tau{=}35\%$)} & 449.12 & 17.95 & 467.07 & \textbf{720.23} & \textbf{57} & \textbf{109} \\
\bottomrule
\end{tabular}
\end{table}

\begin{figure*}[!t]
\centering
\includegraphics[width=0.90\textwidth]{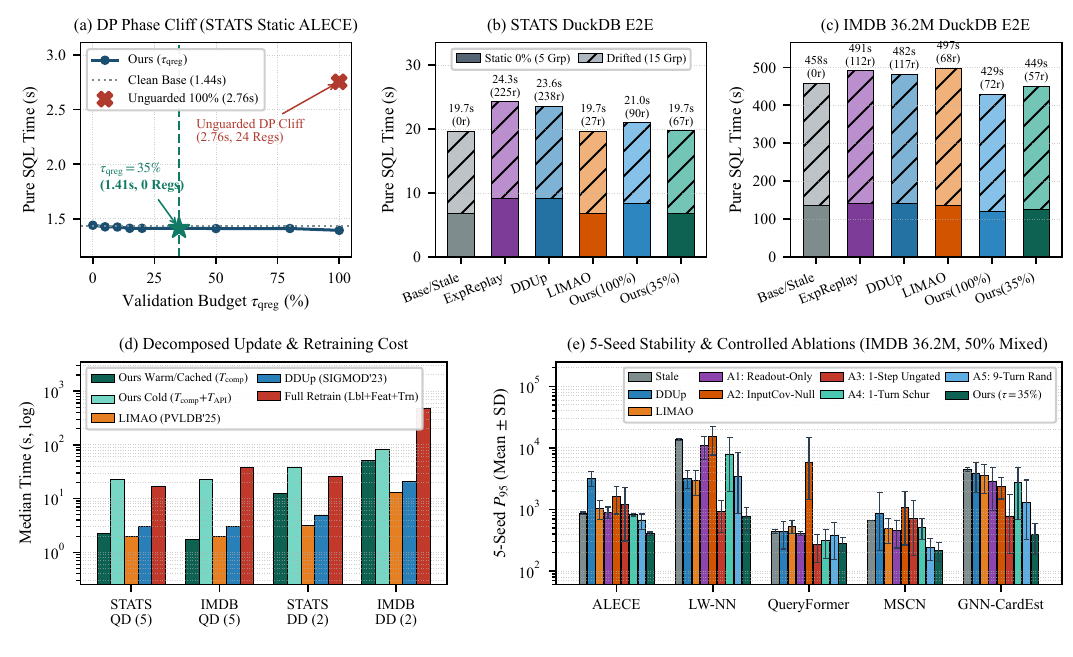}
\caption{Physical SQL execution, update cost, and 5-seed ablations: (a) \texttt{STATS} static \texttt{ALECE} DP cliff; (b)--(c) static + drifted \texttt{DuckDB 2.0.1} SQL time; (d) decomposed update vs.\ retrain cost; (e) 5-seed controlled ablations ($A_1$--$A_5$) on \texttt{IMDB} ($50\%$ mixed drift).}
\label{fig:e2e_speed}
\end{figure*}

\textbf{Eliminating Selinger DP Phase Cliffs in DuckDB 2.0.1:} Fig.~\ref{fig:e2e_speed}(a)--(c) and Table~\ref{tab:e2e} disaggregate physical SQL execution across static ($5$ groups) and drifted ($15$ groups) workloads. Across both datasets, SGD continual baselines (\texttt{ExpReplay}, \texttt{DDUp}, \texttt{LIMAO}) induce $68$--$238$ physical plan regressions and slow down aggregate execution relative to untouched models ($481.93\text{s}$--$496.93\text{s}$ vs.\ $457.59\text{s}$ pure SQL on \texttt{IMDB}).

Crucially, disaggregating static versus drifted snapshots in Table~\ref{tab:e2e} explains why unconstrained surgery ($\tau_{\mathrm{qreg}}=100\%$) exhibited a $+1.50\text{s}$ pure-SQL gap on static \texttt{STATS} ($8.42\text{s}$ vs.\ $6.81\text{s}$): over $90\%$ of that gap arose from a single Selinger DP join-order phase cliff on static \texttt{ALECE}, where unconstrained anchor drift flipped $24$ plans. Clamping $\beta^*$ at $\tau_{\mathrm{qreg}}=35\%$ arrests the update prior to the cliff, cutting static \texttt{STATS} SQL latency from $8.42\text{s} \to \mathbf{6.82\text{s}}$ ($38 \to 10$ regressions), achieving the \textbf{fastest 20-group total end-to-end latency on \texttt{STATS} ($40.17\text{s}$ vs.\ $40.46\text{s}$ \texttt{Base}/\texttt{Stale}, $42.16\text{s}$ \texttt{LIMAO}, $44.02\text{s}$ \texttt{DDUp}, and $44.85\text{s}$ \texttt{ExpReplay})} alongside the lowest 20-group mean query $P_{95}$ ($30.00\text{ms}$). On 36.2M-row \texttt{IMDB}, $\tau_{\mathrm{qreg}}=35\%$ speeds up the $5$ static groups by $9.42\text{s}$ ($135.50\text{s} \to 126.08\text{s}$, mean $P_{95}=816.78\text{ms}$, $42$ speedups vs.\ $17$ regressions) and achieves the \textbf{lowest mean query $P_{95}$ across both drifted ($688.05\text{ms}$) and all $20$ groups ($720.23\text{ms}$)}, fewest regressions among active updaters ($57$), and most plan improvements ($109$), saving $8.47\text{s}$--$47.81\text{s}$ in pure SQL execution ($8.86\text{s}$--$49.63\text{s}$ total E2E) over unmodified and continual-learning baselines.

\begin{table}[!htbp]
\centering
\caption{Clean-Room Update Latency ($T_{\mathrm{comp}}$, $T_{\mathrm{wall}}$) and Warm / Cold Speedups Over Full Retraining (Median Seconds).}
\label{tab:latency}
\setlength{\tabcolsep}{2.25pt}
\renewcommand{\arraystretch}{0.98}
\scriptsize
\begin{tabular}{ll rrrrr rr}
\toprule
\textbf{DB} & \textbf{Estimator} & $T_{\mathrm{comp}}$ & $T_{\mathrm{wall}}$ & \texttt{DDUp} & \texttt{LIMAO} & \texttt{Retrain}$^\ddagger$ & \textbf{Warm} & \textbf{Cold} \\
\midrule
\multirow{7}{*}{\rotatebox{90}{\texttt{STATS}}}
 & \texttt{ALECE} (QD) & \textbf{1.33} & 23.70 & 4.74 & 2.01 & 15.8 & $11.9\times$ & $0.67\times$ \\
 & \texttt{LW-NN} (QD) & \textbf{0.77} & 21.47 & 1.52 & 1.25 & 14.7 & \textbf{$19.1\times$} & $0.68\times$ \\
 & \texttt{QF} (QD) & 3.60 & 24.50 & 3.79 & \textbf{2.26} & 18.2 & $5.1\times$ & $0.74\times$ \\
 & \texttt{MSCN} (QD) & 3.76 & 23.12 & 1.76 & \textbf{1.26} & 19.0 & $5.1\times$ & $0.82\times$ \\
 & \texttt{GNN} (QD) & \textbf{2.52} & 23.30 & 3.06 & 3.00 & 17.8 & $7.1\times$ & $0.76\times$ \\
 & \texttt{DJ-MADE} (DD) & 7.83 & 33.31 & 3.01 & \textbf{2.28} & 15.7 & $2.0\times$ & $0.47\times$ \\
 & \texttt{DJ-Trf} (DD) & 17.10 & 45.09 & 6.29 & \textbf{3.83} & 35.3 & $2.1\times$ & $0.78\times$ \\
\midrule
\multirow{7}{*}{\rotatebox{90}{\texttt{IMDB} 36.2M}}
 & \texttt{ALECE} (QD) & \textbf{0.81} & 21.44 & 4.58 & 2.01 & 32.8 & $40.5\times$ & $1.53\times$ \\
 & \texttt{LW-NN} (QD) & \textbf{0.63} & 21.12 & 1.52 & 1.25 & 31.2 & \textbf{$49.5\times$} & $1.48\times$ \\
 & \texttt{QF} (QD) & \textbf{2.17} & 22.29 & 3.77 & 2.18 & 37.9 & $17.5\times$ & $1.70\times$ \\
 & \texttt{MSCN} (QD) & 2.56 & 20.29 & 1.76 & \textbf{1.26} & 39.5 & $15.4\times$ & $1.95\times$ \\
 & \texttt{GNN} (QD) & \textbf{2.04} & 24.15 & 3.01 & 2.93 & 36.4 & $17.8\times$ & $1.51\times$ \\
 & \texttt{DJ-MADE} (DD) & 48.99 & 81.94 & 16.78 & \textbf{10.36} & 878.7 & \textbf{$17.9\times$} & \textbf{$10.7\times$} \\
 & \texttt{DJ-Trf} (DD) & 66.38 & 95.06 & 25.72 & \textbf{16.54} & 65.1 & $1.0\times$ & $0.68\times$ \\
\bottomrule
\multicolumn{9}{l}{\parbox{0.97\columnwidth}{\vspace{1.5pt}\scriptsize $^\ddagger$Decomposed \texttt{Retrain} (\texttt{Label+Feat+Train}): \texttt{STATS} QD $= 14.0+0.2+(0.5\text{--}4.9)\text{s}$; \texttt{IMDB} QD $= 28.8+1.2+(0.9\text{--}9.1)\text{s}$. On \texttt{IMDB} DD, \texttt{DJ-MADE} trains $6$ tables $\times 20$ full-pass epochs over $36.2\text{M}$ tuples with 2D ANPM ($33.0+845.7=878.7\text{s}$), whereas \texttt{DJ-Trf} runs $500$ sampled 1D mini-batch steps/table ($65.1\text{s}$).}}
\end{tabular}
\end{table}

\begin{table*}[!t]
\centering
\caption{Five-Seed (\texttt{Seeds 42..46}, Unseen $P_{95}$ Mean $\pm$ SD) Controlled Component and Compute-Budget Ablations ($A_1$--$A_5$) on 36.2M-Row \texttt{IMDB} ($50\%$ Mixed Drift).}
\label{tab:ablation}
\setlength{\tabcolsep}{1.55pt}
\renewcommand{\arraystretch}{0.98}
\scriptsize
\begin{tabular}{l rrrrr rrrr}
\toprule
\multirow{2}{*}{\textbf{Method / Ablation ($5$ Seeds)}} & \multicolumn{5}{c}{\textbf{Per-Architecture Unseen Holdout $P_{95}$ (Mean $\pm$ SD)}} & \multicolumn{4}{c}{\textbf{All 25 Runs Aggregate}} \\
\cmidrule(lr){2-6} \cmidrule(lr){7-10}
 & \texttt{ALECE} & \texttt{LW-NN} & \texttt{QF} & \texttt{MSCN} & \texttt{GNN} & \textbf{Geo$P_{95}$} & \textbf{Med$P_{95}$} & \textbf{Geo$P_{50}$} & $\mathrm{Sev}_{>10\times}^{\mathrm{test}}$ \\
\midrule
\texttt{Stale\_Unchanged} ($0$ steps) & $864.5{\pm}46.6$ & $13686.6{\pm}671.0$ & $440.1{\pm}28.0$ & $663.2{\pm}10.0$ & $4523.4{\pm}330.8$ & 1730.7 & 874.3 & 14.1 & \textbf{0.0\%} \\
\texttt{DDUp} (SIGMOD'23, $25$ SGD) & $3241.6{\pm}855.6$ & $3246.8{\pm}1071.9$ & $438.5{\pm}209.8$ & $872.7{\pm}1042.7$ & $3853.8{\pm}1987.8$ & 1512.0 & 2425.6 & 10.7 & 21.6\% \\
\texttt{LIMAO} (PVLDB'25, $25$ SGD) & $1035.9{\pm}343.4$ & $2995.1{\pm}1294.0$ & $539.2{\pm}129.4$ & $492.2{\pm}211.9$ & $3598.8{\pm}1784.2$ & 1170.3 & 914.8 & 11.5 & 7.0\% \\
\midrule
$A_1$: Readout-Only ($\tau{=}35\%$) & $900.4{\pm}195.7$ & $11072.1{\pm}4484.6$ & $411.9{\pm}31.4$ & $453.1{\pm}215.6$ & $2848.3{\pm}1890.1$ & 1277.2 & 801.7 & 12.0 & 4.0\% \\
$A_2$: Input-Cov Null-Space & $1605.2{\pm}758.0$ & $15156.0{\pm}7490.2$ & $5750.6{\pm}8973.1$ & $1063.0{\pm}914.2$ & $2379.6{\pm}897.5$ & 2518.0 & 2119.5 & 11.0 & 29.6\% \\
$A_3$: $1$-Step Uniform Ungated & $1230.6{\pm}1040.3$ & $919.9{\pm}490.3$ & $\mathbf{268.8{\pm}130.3}$ & $708.1{\pm}700.0$ & $772.4{\pm}981.2$ & 527.3 & 492.8 & 8.9 & 26.2\% \\
$A_4$: $1$-Turn Schur ($3$ Steps) & $827.6{\pm}43.8$ & $7925.5{\pm}6771.2$ & $318.6{\pm}160.1$ & $520.3{\pm}199.6$ & $2760.7{\pm}2114.4$ & 925.3 & 662.9 & 10.6 & 6.5\% \\
$A_5$: $9$-Turn Rand ($27$ Steps) & $661.9{\pm}184.4$ & $3453.8{\pm}5088.2$ & $386.3{\pm}234.2$ & $243.3{\pm}95.5$ & $1312.7{\pm}1710.9$ & 571.4 & 451.6 & 8.1 & 17.7\% \\
\midrule
\textbf{Ours ($1$-Turn, $\le 3$ Steps, $0$ API)} & $643.9{\pm}112.9$ & $\mathbf{687.0{\pm}244.3}$ & $592.3{\pm}187.7$ & $501.6{\pm}51.8$ & $1186.2{\pm}1778.5$ & 594.4 & 539.5 & 8.3 & 12.8\% \\
\textbf{Ours (Live Agent, $\tau_{\mathrm{qreg}}{=}35\%$)} & $\mathbf{404.7{\pm}25.9}$ & $767.7{\pm}311.8$ & $282.9{\pm}72.4$ & $\mathbf{215.7{\pm}73.8}$ & $\mathbf{389.1{\pm}204.9}$ & \textbf{358.3} & \textbf{362.2} & \textbf{6.9} & 15.2\% \\
\bottomrule
\end{tabular}
\end{table*}

\subsection{Update Efficiency, Zero-API Replay, and Ablations (Q4, Q5)}
\label{sec:exp_ablation}

\textbf{Decomposed Update Latency, Cold/Warm Speedups, and Zero-API Program Replay:} Table~\ref{tab:latency} and Fig.~\ref{fig:e2e_speed}(d) report both local GPU/CPU math compute latency $T_{\mathrm{comp}}$ (incorporating graph introspection, Jacobian tracing, Schur-GCV solving, Gates 1--4, and $<20\text{ms}$ Pareto ray calibration) and cold-start wall-clock latency $T_{\mathrm{wall}} = T_{\mathrm{comp}} + T_{\mathrm{API}}$, alongside decomposed \texttt{Full\_Retrain\_Ref} cost (exact SQL label collection $+$ featurization $+$ neural training; note that all online QD updaters—\textbf{Ours}, \texttt{DDUp}, and \texttt{LIMAO}—consume passively logged slow-query execution telemetry over $\le 200$ queries, or $\approx 2.4\text{s}$ amortized SQL cost if actively queried, versus $2{,}400$ queries requiring $28.8\text{s}$ for full \texttt{IMDB} retraining). On 36.2M-row \texttt{IMDB}, $T_{\mathrm{comp}}$ completes in \textbf{$0.63\text{s}$--$2.56\text{s}$} across all five QD models (\textbf{$15.4\times$--$49.5\times$ warm speedup} and \textbf{$1.48\times$--$1.95\times$ cold-start wall-clock speedup} over $31.2\text{s}$--$39.5\text{s}$ full retraining) and in \textbf{$48.99\text{s}$} on 6-table \texttt{DistJoin-MADE} (\textbf{$17.9\times$ warm} and \textbf{$10.7\times$ cold-start speedup} over $878.7\text{s}$ retraining).

To empirically validate warm zero-API operation across continuous drift cycles, we freeze the AST surgery script synthesized on the initial \texttt{+10\%\_Insert} snapshot of each QD architecture and replay it directly ($T_{\mathrm{API}} = 0.0\text{s}$) across all $11$ \texttt{STATS} and $10$ \texttt{IMDB} dynamic drift snapshots ($105$ tasks total; Table~\ref{tab:drift}A and dashed teal curve in Fig.~\ref{fig:drift}a--g). Zero-API cached replay executes in median $2.28\text{s}$ on \texttt{STATS} and $1.45\text{s}$ on \texttt{IMDB}, lowering 5-QD geometric mean $P_{95}$ to \textbf{$27.98$} on \texttt{STATS} and \textbf{$377.86$} on \texttt{IMDB}—retaining \textbf{$98.2\%$} of live-agent $P_{95}$ reduction on \texttt{IMDB} and outperforming \texttt{LIMAO} ($28.07$ / $1307.02$) and \texttt{Full\_Retrain\_Ref} ($28.65$ / $1003.73$) on both benchmarks without a single recurring LLM API call. For $2.53\times 10^6$-key \texttt{IMDB} DD contractions, Proposition~\ref{prop:join_adjoint} reduces active GPU VRAM from $>73.1\text{ GiB}$ (naive autograd OOM) to \textbf{$1.44\text{ GiB}$} with $<10^{-6}$ relative Frobenius discrepancy.

\textbf{Matched Five-Seed Stability and Controlled Component Ablations:} Table~\ref{tab:ablation} and Fig.~\ref{fig:e2e_speed}(e) evaluate all five QD architectures across five matched telemetry split seeds (\texttt{Seeds 42..46}, $25$ runs per method) on 36.2M-row \texttt{IMDB} ($50\%$ mixed update) against five controlled ablations:
\begin{enumerate}[leftmargin=1.35em,label=\arabic*)]
    \item \emph{$A_1$ (Single-Layer Readout-Only + 4-Gate + $\tau=35\%$):} Restricting $\mathcal{S}$ to the final scalar readout layer leaves $P_{95}$ at $900.4$ on \texttt{ALECE}, $11072.1$ on \texttt{LW-NN}, and $2848.3$ on \texttt{GNN-CardEst} (25-run GeoMean $1277.2$ vs.\ \textbf{$358.3$}), confirming that cross-attention, range-MLP, and message-passing bottlenecks require multi-layer tangent editing.
    \item \emph{$A_2$ (Layer-Local Input-Covariance Null-Space):} Replacing our functional Schur complement $S$ with $\ker(X_{\mathrm{anc}}^\top)$ projection degrades 25-run GeoMean $P_{95}$ to $2518.0$ ($\mathrm{Sev}_{>10\times}^{\mathrm{test}} = 29.6\%$; $15156.0$ on \texttt{LW-NN}) due to hidden-subspace rank collapse.
    \item \emph{$A_3$ ($1$-Step Uniform Ungated Heuristic):} Removing re-linearization, Gates 1--4, and $\tau_{\mathrm{qreg}}=35\%$ ray calibration triggers severe anchor instability across seeds ($\mathrm{Sev}_{>10\times}^{\mathrm{test}} = 37.2\%$ on \texttt{ALECE} with $P_{95} = 1230.6 \pm 1040.3$; $\mathrm{Sev}_{>10\times}^{\mathrm{test}} = 44.2\%$ on \texttt{GNN-CardEst}).
    \item \emph{$A_4$ (Deterministic $1$-Turn $3$-Step Default Schur-GCV, $0$ LLM) vs.\ Matched-Budget \textbf{Ours ($1$-Turn)} and $A_5$ ($9$-Turn Random/Grid Search, $27$ Steps):} Running our closed-form multi-layer Schur-GCV solver and four-gate Pareto sandbox with fixed default 3D/2D slot weights ($A_4$) already outperforms \texttt{Stale} ($1730.7$), \texttt{DDUp} ($1512.0$), and \texttt{LIMAO} ($1170.3$) at GeoMean $P_{95} = 925.3$ ($\mathrm{Sev}_{>10\times}^{\mathrm{test}} = 6.5\%$). Crucially, two compute-budget controls isolate the source of the remaining gain: (a) under the \emph{exact same $1$-turn, $\le 3$-step budget as $A_4$}, executing a single cached topology proposal (\textbf{Ours $1$-Turn}, $0$ API, $0.45\text{s}$ median compute) lowers 25-run GeoMean $P_{95}$ to $\mathbf{594.4}$ and slashes \texttt{LW-NN} by $11.5\times$ ($7925.5 \to \mathbf{687.0}$); and (b) granting a zero-LLM random/grid search $T_{\max}=9$ full turns ($27$ GN steps over Eq.~\eqref{eq:sandbox_dof}'s domain $\xi$, $A_5$) plateaus at GeoMean $P_{95} = 571.4$ (\texttt{LW-NN} $3453.8$, \texttt{GNN} $1312.7$, $\mathrm{Sev}_{>10\times}^{\mathrm{test}} = 17.7\%$). Directed white-box Jacobian spectral diagnosis (\textbf{Ours Live}, $\tau_{\mathrm{qreg}}=35\%$) reaches \textbf{$358.3$} ($2.58\times$ lower than $A_4$ and $1.59\times$ lower than $27$-step $A_5$, with lower $\mathrm{Sev}_{>10\times}^{\mathrm{test}}=15.2\% < 17.7\%$), confirming that the gain comes from informed spectral slot/damping parameterization rather than unrolled multi-turn search.
\end{enumerate}

\section{Limitations, Scope Boundaries, and Conclusion}
\label{sec:conclusion}

\textbf{Scope Boundaries and Limitations:} Four operational boundaries define the scope of our framework:
\begin{enumerate}[leftmargin=1.35em,label=\arabic*)]
    \item \emph{Schema-Altering DDL Operations:} Because Problem~\eqref{eq:maintenance_obj} preserves exact parameter dimensionality ($\dim(\Theta')=\dim(\Theta_0)=P$), \texttt{ALTER TABLE} statements adding new tables or predicate columns require input-embedding expansion prior to closed-form surgery.
    \item \emph{Star/Clique Equi-Join Scope and Conditional-Independence Ceiling on DD Models:} While our framework supports arbitrary cyclic and composite-key joins on QD estimators (Table~\ref{tab:drift}B), Proposition~\ref{prop:join_adjoint}'s DD contraction targets single-equivalence-class star/clique joins under per-table conditional independence; extending analytical partner-table adjoints to multi-key join-factor graphs (as in FactorJoin~\cite{wu2023factorjoin}) is an important next step.
    \item \emph{Out-of-Span Holdout Anchor Drift Under $P \gg n_a$:} When parameter dimension $P$ vastly exceeds anchor buffer size $n_a$ on skewed multi-join range workloads, holdout anchors orthogonal to $\mathrm{rowspan}(\Phi_a)$ can exceed validation $\tau_{\mathrm{qreg}}$; incorporating sketch-augmented anchor Gram coverage can further tighten out-of-sample stability.
    \item \emph{Cold-Start API Latency:} Initial cold-start LLM synthesis adds $18.1\text{s}$--$34.2\text{s}$ of remote API latency; as verified across $105$ drift tasks, caching synthesized AST programs per estimator topology eliminates recurring API calls ($T_{\mathrm{API}} = 0\text{s}$) during continuous maintenance.
\end{enumerate}

\textbf{Conclusion:} We presented an in-place weight-space surgery framework for post-deployment maintenance of learned cardinality estimators across static long-tail errors and multi-ratio data drift. By combining computational-graph introspection, $1.44\text{ GiB}$ memory-bounded $2.53\times 10^6$-key differentiable star-join contraction with active-key survival renormalization, AST-verified re-linearized functional Schur-complement GCV solving with zero causal-mask leakage, and a four-gate SQL physical safety sandbox with Pareto anchor-budget ray calibration ($\tau_{\mathrm{qreg}}=35\%$), our method repairs seven QD and DD estimator architectures with zero SGD iterations and zero added parameters. Extensive clean-room experiments on \texttt{STATS} and 36.2M-row \texttt{IMDB} with \texttt{DuckDB 2.0.1} physical execution demonstrate consistent Q-error distribution compression, elimination of Selinger DP join-order latency cliffs, $98.2\%$ drift-gain retention under zero-API cached replay on \texttt{IMDB}, and $15.4\times$--$49.5\times$ warm ($17.9\times$ warm / $10.7\times$ cold-start on 6-table \texttt{IMDB DistJoin-MADE}) speedups over full retraining.

\IEEEtriggeratref{20}
\bibliographystyle{IEEEtran}
\bibliography{references}

\end{document}